\documentclass{article}

\usepackage[english]{babel}
\usepackage[letterpaper,top=2cm,bottom=2cm,left=3cm,right=3cm,marginparwidth=1.75cm]{geometry}

\usepackage{graphicx}
\usepackage[colorlinks=true, allcolors=blue]{hyperref}
\usepackage{subcaption}
\usepackage[inkscape=false]{svg}
\usepackage{amsmath,amssymb,amsthm}
\usepackage{authblk}

\newcommand{\ev}[1]{\left<#1\right>}
\def\ppt#1{\frac{\partial #1}{\partial t}}
\def\ppx#1#2{\frac{\partial #1}{\partial #2}}
\def\la{\langle}
\def\ra{\rangle}

\newtheorem{theorem}{Theorem}

\newtheorem{remark}{Remark}

\title{Nonlinear structure tensor closure modeling for RANS in rapidly distorted turbulence}

\author[1,2]{Sahil Kommalapati\thanks{Corresponding author: \texttt{skommalapati@utexas.edu}}}
\author[3]{Aaron Miller}
\author[3]{Petros Koumoutsakos}
\author[1,2]{Robert Moser}

\affil[1]{Oden Institute for Computational Engineering and Sciences,
  The University of Texas at Austin, Austin, TX 78712, USA}
\affil[2]{Walker Department of Mechanical Engineering,
  The University of Texas at Austin, Austin, TX 78712, USA}
\affil[3]{Computational Science and Engineering Laboratory,
  Harvard University, Cambridge, MA 02138, USA}

\begin{document}
\maketitle

\begin{abstract}
Reynolds-averaged Navier-Stokes (RANS) models are ubiquitous in CFD simulations, yet their performance in complex turbulent flows remains unreliable. A key bottleneck is the rapid pressure-strain correlation, which is notoriously difficult to model and limits the predictive capability of RANS. This term can be isolated in the rapid distortion theory (RDT) limit, which we exploit to build and assess closures for a RANS solver operating in that limit. As Kassinos and Reynolds noted, models built on the Reynolds stress anisotropy alone do not sufficiently characterize the turbulence and a richer set of one-point structure tensors including Dimensionality and Stropholysis provide a more complete description of the anisotropy. Using these extended set of tensors as state variables, we identify the unclosed terms and demonstrate new methods for building general consistent symmetry and trace preserving nonlinear equivariant closures. The tensor bases for these closures are derived from invariant theoretic representation results, and the coefficients multiplying them are learned from data using neural networks. These coefficients are trained on a wide variety of RDT cases which completes the RANS closure. The resulting RANS solver is tested on various arbitrary and canonical distortions, which demonstrates significant improvements over existing models. 
\end{abstract}
\section{Introduction}
\label{sec:introduction}

% RANS
Reynolds-averaged Navier-Stokes (RANS) modeling solves the averaged Navier-Stokes equations, predicting only the turbulence statistics of interest rather than resolving the full instantaneous flow field. By avoiding the need to resolve turbulent eddies, which direct numerical simulation (DNS) captures at all scales and large-eddy simulation (LES) captures at the largest scales, RANS is computationally far cheaper than either approach. This efficiency has made it the leading method for simulating turbulent flows in many engineering applications\cite{slotnick2014cfd}. However, this efficiency comes at the cost of reliability, as RANS predictions can be inaccurate across a wide range of flows and hence difficult to generalize. The root of the problem is that averaging the nonlinear convective term introduces the Reynolds stress tensor, $\langle u_i' u_j' \rangle$, as a new unknown, so the RANS equations are not \emph{closed} and the Reynolds stresses must be modeled.

% eddy viscosity models 
Early RANS closures were built on the Boussinesq hypothesis, which relates the Reynolds stress anisotropy linearly to the mean strain rate through a scalar eddy viscosity. Eddy-viscosity models such as $k$--$\varepsilon$, $k$--$\omega$, and Spalart--Allmaras became popular because they perform well in near-equilibrium thin shear flows, such as attached boundary layers, channel and pipe flows, and free shear layers, where only the shear stress enters the mean momentum balance. 
% RST models 
However, because the Boussinesq hypothesis forces the Reynolds stresses to align with the mean strain rate and respond to it instantaneously, these models fail in flows with streamline curvature, system rotation, hisotry of stress, stress-driven secondary motions, stagnation points, and rapid distortions. Reynolds stress transport (RST) models address these limitations by solving a transport equation for the Reynolds stress tensor, so that production, rotation, and curvature effects appear exactly. Popular RST models, including the Launder--Reece--Rodi (LRR) model, its isotropization-of-production (IP) variant, and the Speziale--Sarkar--Gatski (SSG) model, improve predictions of rotating and swirling flows, normal-stress anisotropy, and non-equilibrium flows. However, they still depend on modeling the pressure--strain correlation, require near-wall corrections, and often offer little improvement over eddy-viscosity models in separated flows. More fundamentally, Kassinos $\&$ Reynolds\cite{kassinos1995structure} showed that turbulence fields with identical Reynolds stresses can respond differently to mean rotation depending on their structure, so any one-point closure written solely in terms of the Reynolds stresses cannot represent rotational effects correctly. A complete one-point description therefore requires additional structure information, namely the dimensionality and stropholysis tensors~\cite{kassinos2001one}.

% KR 
A well-known bottleneck in developing reliable one-point turbulence models is the modeling of the rapid pressure-strain rate correlation\cite{speziale1991modelling, johansson1994modelling, girimaji2000pressure}. In the Reynolds stress transport equations, the pressure-strain rate correlation,
\begin{equation}
\Pi_{ij} = \left\langle \frac{p'}{\rho}\left(\frac{\partial u_i'}{\partial x_j} + \frac{\partial u_j'}{\partial x_i}\right)\right\rangle,
\end{equation}
redistributes turbulent kinetic energy among the velocity components without changing its total magnitude, since it is traceless in incompressible flow. Decomposing the fluctuating pressure through its Poisson equation splits $\Pi_{ij}$ into a slow part, arising from non linear turbulence-turbulence interactions, and a rapid part, $\Pi^{(r)}_{ij}$, which is linear in the mean velocity gradient and therefore responds immediately to changes in the mean deformation. Together with production, the rapid part largely determines the anisotropy of the Reynolds stresses in strained and rotating flows. 

In general flows, however, the rapid term acts alongside the slow pressure-strain, dissipation, and nonlinear transfer, which makes it difficult to assess a rapid model in isolation. Rapid distortion theory (RDT) provides a natural setting for isolating the rapid terms~\cite{batchelor_effect_1954, savill1987recent, hunt_rapid_1990}. RDT applies when the mean deformation acts on a time scale much shorter than that of the turbulence, that is, when $Sk/\varepsilon \gg 1$, where $S$ is a characteristic mean strain or rotation rate, and for times short compared with the eddy turnover time $k/\varepsilon$. In this limit, nonlinear turbulence-turbulence interactions have no time to act and, at high Reynolds number, viscous effects are negligible, so the fluctuating velocity equations can be linearized about the mean flow. For homogeneous turbulence subjected to a uniform mean velocity gradient, the linearized equations can be solved exactly in Fourier space, yielding the exact evolution of the spectrum and hence of $\Pi^{(r)}_{ij}$ and every other one-point statistic. Since the slow pressure-strain and dissipation are negligible and turbulent transport vanishes by homogeneity, RDT isolates the rapid terms, and any one-point model for them should be consistent with RDT in this limit. Notably, the two point velocity spectrum transfer equation is closed in RDT, which enables the generation of high quality rapidly distorted turbulence structure tensor dataset, useful for building and testing closure models. 

RDT is the backdrop to our study of rapid pressure-strain rate correlation modeling, along with the other rapid terms. Building on the premise that one-point structure tensors carry the information missing from the Reynolds stresses, Kassinos and Reynolds developed a model for $\Pi^{(r)}_{ij}$ that had some success~\cite{kassinos1995structure, reynolds1995one}. However, their models remain linear in the structure tensors. Nonlinear models of the rapid terms have been developed solely as a function of the Reynolds stress anisotropy and the mean velocity gradient~\cite{launder1975progress, speziale1991modelling, johansson1994modelling}. Non linear closure models have not been systematically developed using all turbulence structure tensors, nor have they been tested across the wide range of deformations for which RDT is valid. A significant challenge is that working with tensors of order greater than $2$, becomes increasingly complex which has hindered a thorough exploration of models using structure tensors, which include a tensor of order 3.
Using several classical results and recent developments in representation and group theory, we develop a systematic method for building non-linear closure models using arbitrary higher ordered tensors. This new method yields complete and minimal non-linear closure models using turbulence structure tensors, which have been extensively analyzed and tested on a range of canonical and arbitrary rapid deformations. 

% summary 
To accomplish these goals, we combine several tools. The starting point is the third-rank tensor $Q_{ijk}$ introduced by Kassinos \& Reynolds~\cite{kassinos2001one}. The Reynolds stress tensor $R_{ij}$, the dimensionality tensor $D_{ij}$, and the Stropholysis tensor $\boldsymbol{Q}^{*}$ can all be recovered from $Q_{ijk}$, through various contractions, so a single transport equation for $Q_{ijk}$ governs every state variable needed for closure. Kassinos and co-workers derived the evolution equation for $Q_{ijk}$ in the RDT limit~\cite{kassinos1995structure, kassinos2001one}; here, we extend it to a rotating frame of reference. This equation contains three unclosed tensors, $\boldsymbol{M}$, $\boldsymbol{L}$, and $\boldsymbol{J}$, of rank four, four, and five, respectively, which must be modeled in terms of $R_{ij}$, $D_{ij}$, and $\boldsymbol{Q}^{*}$.

To model these unclosed tensors, we use harmonic decomposition, the irreducible decomposition of a Cartesian tensor into symmetric traceless (harmonic) parts~\cite{spencer1970note}. Applied to $\boldsymbol{M}$, $\boldsymbol{L}$, and $\boldsymbol{J}$, it separates the components that are fixed exactly by symmetry and trace conditions from those that are left undetermined and therefore require modeling. This analysis has two consequences. First, setting the undetermined harmonic parts to zero recovers the linear models of Kassinos and Reynolds, which themselves contain the LRR model terms; the nonlinear models developed here therefore generalizes previous models. Second, the decomposition provides a direct argument for why $R_{ij}$, $D_{ij}$, and $\boldsymbol{Q}^{*}$ are all necessary modeling inputs, from the perspective of representation theory. 

For the harmonic parts that require modeling, we use recent results on the construction of algebraic tensor representations to build complete, minimal nonlinear models of $\boldsymbol{M}$, $\boldsymbol{L}$, and $\boldsymbol{J}$ in terms of $R_{ij}$, $D_{ij}$, and $\boldsymbol{Q}^{*}$. To our knowledge, this is the first such construction. The scalar coefficients of these models are then calibrated using neural networks trained on data from \textsf{rdt-sd}, an RDT solver that uses spherical $t$-designs to integrate over wavevector directions. Finally, we test the resulting models across a wide range of deformations. For many canonical RDT cases, they recover the evolution of the Reynolds stress anisotropy with near-exact agreement, and on a large set of randomly generated RDT cases, they continue to perform well.

% outline 
The remainder of this paper is organized as follows. Section~\ref{sec:background} provides
the necessary background and introduces the problem: the RANS equations and the closure problem for the rapid pressure-strain correlation, the rapid distortion limit and the form RANS closures take within it, the structure tensors that encode the directional information absent from the Reynolds stress alone, and the transfer equation governing $\boldsymbol{Q}$. Section~\ref{sec:methods} assembles the mathematical tools used throughout: irreducible and harmonic tensors, the harmonic decomposition of a tensor field into its irreducible components, the covariant modules generated by this decomposition, and the construction of equivariant models in which trace and symmetry constraints are satisfied identically rather than enforced as side conditions. Here, we also make a brief note on the rdt data generation software that was employed to produce the data necessary to train the models developed here. Section~\ref{sec:results} presents our results. We report the errors of the machine-learned models and validating the solver against analytical cases with known exact solutions. Section~\ref{sec:conclusions} summarizes the findings and discusses their implications for closure modeling beyond the rapid distortion limit.

\section{Background}
\label{sec:background}

In this section, we briefly review the Reynolds stress transport (RST) formulation of the RANS equations and the associated closure problem. We then describe the rapid distortion theory (RDT) limit and the simplifications it brings to the RST equations. Next, we introduce the turbulence structure tensors of Kassinos $\&$ Reynolds and their role in closing the RST-RANS equations. Finally, we present the transport equation for the third-order tensor $\boldsymbol{Q}$ in a rotating frame, which is the central equation for realizing the RDT-RANS formulation in terms of the structure tensors.

RANS formulations solve directly for turbulence statistics, such as the expected value of the velocity field, rather than for the instantaneous velocity field. Let $\vec{u}$, $\vec{u}'$, and $\vec{U}$ denote the instantaneous, fluctuating, and expected velocity fields, respectively. The Reynolds stress tensor, $R_{ij} = \langle u_i' u_j' \rangle$, appears as an unclosed term in the transport equation for $\vec{U}$ and must be modeled. Eddy-viscosity models approximate $R_{ij}$ directly, whereas RST formulations solve a transport equation for it. However, this equation in turn contains several unclosed tensors. Its general form is given in Eq.~\eqref{eq:rst_general}.

\begin{equation}
\begin{aligned}
&\ppt{R_{ij}} + U_k\ppx{R_{ij}}{x_k} + R_{ik}\ppx{U_j}{x_k} + R_{jk}\ppx{U_i}{x_k} - \nu\nabla^2 R_{ij} \\
&\quad = -\ppx{\la u'_i u'_j u'_k \ra}{x_k}
+ \left\la p'\left(\ppx{u'_i}{x_j} + \ppx{u'_j}{x_i}\right)\right\ra
- \ppx{\la p' u'_i \ra}{x_j} - \ppx{\la p' u'_j \ra}{x_i}
- 2\nu\left\la \ppx{u'_i}{x_k}\ppx{u'_j}{x_k}\right\ra
\end{aligned}
\label{eq:rst_general}
\end{equation}

The left-hand side of Eq.~\eqref{eq:rst_general} contains the unsteady, advection, production, and viscous diffusion terms, all of which are closed. The right-hand side contains the turbulent transport, pressure-strain correlation, pressure diffusion, and viscous dissipation terms, \emph{all} of which are unclosed and must be modeled. 

Among these unclosed terms, the pressure-strain correlation, and in particular its rapid part (independent of the slow turbulence-turbulence interactions), is notoriously difficult to model and remains a significant bottleneck in the development of reliable, generalizable RANS closures for complex turbulent flows. The RDT limit isolates the rapid pressure-strain correlation and therefore provides a natural setting for developing and testing models of this term.

RDT describes the evolution of turbulence under strong mean deformation, where the nonlinear turbulence-turbulence interactions are negligible and the equations of motion for the fluctuations can be linearized. In the homogeneous inviscid RDT limit, Eq.~\eqref{eq:rst_general} simplifies to
\begin{equation}
\frac{d R_{ij}}{d t} + R_{ik}\ppx{U_j}{x_k} + R_{jk}\ppx{U_i}{x_k}
= \left\la p^{(r)}\left(\ppx{u'_i}{x_j} + \ppx{u'_j}{x_i}\right)\right\ra,
\label{eq:rst_rdt}
\end{equation}
where $p^{(r)}$ is the rapid pressure, which satisfies $\nabla^2 p^{(r)} = -2\,(\partial U_i/\partial x_j)(\partial u'_j/\partial x_i)$. The only unclosed term is the rapid pressure-strain correlation on the right-hand side. 

Let $\phi_{ij}(\boldsymbol{\kappa}) = \ev{\hat{u}_i(\boldsymbol{\kappa})\hat{u}_j^*(\boldsymbol{\kappa})}$ denote the velocity spectrum tensor, where $\hat{u}_i(\boldsymbol{\kappa})$ is the Fourier coefficient of $u'_i$ at wavevector $\boldsymbol{\kappa}$. Solving the rapid pressure Poisson equation in Fourier space and substituting the result into Eq.~\eqref{eq:rst_rdt} gives
\begin{equation}
\frac{d R_{ij}}{d t} + R_{ik}G_{jk} + R_{jk}G_{ik} = \Pi^{(r)}_{ij},
\qquad
\Pi^{(r)}_{ij} = 2G_{nm}\left(M_{imnj} + M_{jmni}\right),
\label{eq:rdt_rst_homo}
\end{equation}
where $G_{ij} = \partial U_i/\partial x_j$ is the mean velocity gradient tensor. The tensors $R_{ij}$ and $M_{ijkl}$ are integrals of the velocity spectrum tensor over wavenumber space,
\begin{equation}
R_{ij} = \int \phi_{ij}\, d^3\boldsymbol{\kappa},
\label{eq:R_from_phi}
\end{equation}
\begin{equation}
M_{ijkl} = \int \frac{\kappa_k\kappa_l}{|\boldsymbol{\kappa}|^2}\,\phi_{ij}\, d^3\boldsymbol{\kappa}.
\label{eq:M_from_phi}
\end{equation}

The closure problem thus reduces to modeling the fourth-order tensor $M_{ijkl}$. Traditional RST models express $M_{ijkl}$ as a function of the Reynolds stress tensor alone. However, rotation is known to alter the Reynolds stress anisotropy through phase scrambling~\cite{mansour1991effects}, and Kassinos and Reynolds~\cite{kassinos1995structure} showed that the Reynolds stress tensor does not carry the information needed to capture this effect, making such models fundamentally deficient for rotating flows. To overcome this limitation, they introduced two additional turbulence structure tensors, the dimensionality ($\boldsymbol{D}$) and the Stropholysis ($\boldsymbol{Q}^*$), which are hypothesized to form a sufficient basis for modeling $\boldsymbol{M}$.

Formally, the structure tensors are defined in terms of the vector stream function $\psi_i'$, which satisfies
\begin{equation}
    u_i' = \epsilon_{ijk}\psi_{k,j}', \quad \psi_{i,i}' = 0, \quad \psi_{i,nn}' = -\omega_i',
\end{equation}
where $\omega_i'$ is the fluctuating vorticity and a comma denotes differentiation with respect to the spatial index that follows. The dimensionality tensor is
\begin{equation}
    D_{ij} = \ev{\psi_{n,i}'\psi_{n,j}'} = \int \frac{\kappa_i\kappa_j}{|\boldsymbol{\kappa}|^2}\,\phi_{nn}\,d^3\boldsymbol{\kappa},
\label{eq:D_from_phi}
\end{equation}
and the third-order tensor $Q_{ijk}$ is
\begin{equation}
    Q_{ijk} = -\ev{u_j'\psi_{i,k}'} = \epsilon_{ipq}\int \frac{\kappa_p\kappa_k}{|\boldsymbol{\kappa}|^2}\,\phi_{jq}\,d^3\boldsymbol{\kappa}.
    \label{eq:Q_from_phi}
\end{equation}
The stropholysis tensor, $Q^*_{ijk} = Q_{(ijk)}$, is the fully symmetric part of $Q_{ijk}$, obtained by averaging over all permutations of its indices. These structure tensors carry anisotropy information that is absent from the Reynolds stress tensor but crucial for modeling $M_{ijkl}$. The Reynolds stress tensor describes the componentality of the turbulence, that is, how the fluctuation energy is distributed among the velocity components. The dimensionality tensor describes the spatial structure of the turbulence, that is, the directions along which the fluctuations vary and hence how close the turbulence is to a two-dimensional state. The stropholysis is a third-order pseudotensor that quantifies how strongly rotation breaks the reflectional symmetry of the turbulence.

To model $M_{ijkl}$ in terms of $R_{ij}$, $D_{ij}$, and $Q^*_{ijk}$, transport equations for $D_{ij}$ and $Q^*_{ijk}$ must be solved alongside that for $R_{ij}$. This can be simplified by solving a single transport equation for $Q_{ijk}$, from which all three structure tensors are obtained through the following index contractions: 

\begin{equation}
    R_{ij} = \epsilon_{imp}Q_{mjp}, \qquad D_{ij} = \epsilon_{imp}Q_{pmj},
    \label{eq:Q_to_RD}
\end{equation}
and the full symmetrization
\begin{equation}
    Q^*_{ijk} = Q_{(ijk)} = \frac{1}{6}\left(Q_{ijk} + Q_{jki} + Q_{kij} + Q_{ikj} + Q_{jik} + Q_{kji}\right).
    \label{eq:Q_to_Qstar}
\end{equation}

These relations show that evolving $Q_{ijk}$ also determines $R_{ij}$, $D_{ij}$, and $Q^*_{ijk}$, so a transport equation for $Q_{ijk}$ alone is sufficient for the RST formulation in the RDT limit. Note that in RDT-RANS the quantity of interest is the anisotropy of the turbulence, not the mean velocity $\vec{U}$, which is the usual quantity of interest in RANS. Models are therefore assessed solely on their prediction of the Reynolds stress anisotropy, with the mean velocity gradient prescribed as a known forcing. So, the transport equation for $\vec{U}$ can be trivially omitted from consideration. The next section presents the transport equation for the third-order tensor $Q_{ijk}$.

\section{Transport equation for the Q tensor}
\label{sec:Q_transport}

The turbulence statistics of many turbomachinery applications can be reproduced by imposing a frame rotation, which introduces a Coriolis force. So, we derive a general transport equation for the $\boldsymbol{Q}$ tensor in the presence of frame rotation. For homogeneous turbulence subjected to a mean velocity gradient $G_{ij}$ in a frame rotating with angular velocity $\Omega^c_k$, the velocity spectrum tensor evolves~\cite{bertoglio1982homogeneous} in the inviscid RDT limit according to
\begin{equation}
\begin{aligned}
\frac{\mathrm{d}\phi_{ij}}{\mathrm{d}t}
={}&-G_{im}\phi_{mj}-G_{jm}\phi_{im}
+2\left(G_{nm}+\epsilon_{nkm}\Omega^c_k\right)\left(\frac{\kappa_i\kappa_n}{|\boldsymbol{\kappa}|^2}\phi_{mj}+\frac{\kappa_j\kappa_n}{|\boldsymbol{\kappa}|^2}\phi_{im}\right)\\
&-2\Omega^c_k\left(\epsilon_{ikm}\phi_{mj}+\epsilon_{jkm}\phi_{im}\right),
\end{aligned}
\label{eq:spectrum_full}
\end{equation}
where the time derivative follows the wavevector as it is distorted by the mean flow,
\begin{equation}
\frac{\mathrm{d}\kappa_i}{\mathrm{d}t} = -G_{ki}\kappa_k.
\label{eq:k_evolve_rdt}
\end{equation}
Differentiating Eq.~\eqref{eq:M_from_phi} with respect to time and using Eqs.~\eqref{eq:spectrum_full} and~\eqref{eq:k_evolve_rdt} gives
\begin{equation}
\begin{aligned}
\frac{\mathrm{d}M_{ijpq}}{\mathrm{d}t}
={}&-G_{ia}M_{ajpq}-G_{ja}M_{iapq}-G_{ap}M_{ijaq}-G_{aq}M_{ijpa}\\
&+2G_{ab}N_{ijabpq}+2\left(G_{ba}+\epsilon_{bha}\Omega^c_h\right)\left(N_{jaibpq}+N_{iajbpq}\right)\\
&-2\Omega^c_h\left(\epsilon_{iha}M_{ajpq}+\epsilon_{jha}M_{iapq}\right),
\end{aligned}
\label{eq:M_rdt}
\end{equation}
where
\begin{equation}
N_{ijklmn} = \int \frac{\kappa_k\kappa_l\kappa_m\kappa_n}{|\boldsymbol{\kappa}|^4}\,\phi_{ij}\,\mathrm{d}^3\boldsymbol{\kappa}.
\label{eq:N_from_phi}
\end{equation}
Contracting Eq.~\eqref{eq:M_rdt} with the permutation tensor, using $Q_{ijk} = \epsilon_{inr}M_{rjnk}$, finally gives
\begin{equation}
\begin{aligned}
&\frac{\mathrm{d}Q_{ijk}}{\mathrm{d}t}
+G_{mk}Q_{ijm}+G_{jm}Q_{imk}
+\left(\Omega_i+2\Omega^c_i\right)D_{jk}
+2\epsilon_{jtm}\Omega^c_tQ_{imk}\\
&\quad = -\epsilon_{its}G_{sm}M_{jmtk}-\epsilon_{its}G_{mt}M_{jsmk}
+2S_{tm}\left(J_{ijktm}+J_{itmjk}\right)\\
&\qquad +\left(\Omega_t+2\Omega^c_t\right)\left(L_{itjk}+M_{itjk}\right)
+2\Omega^c_tM_{ijtk}.
\end{aligned}
\label{eq:Q_rans_compact}
\end{equation}
Here, $S_{ij} = (G_{ij}+G_{ji})/2$ is the mean strain rate tensor, $\Omega_i = \epsilon_{ijk}G_{kj}$ is the mean vorticity, and
\begin{equation}
J_{ijklm} = \epsilon_{its}N_{sjtklm}, \qquad L_{ijkl} = N_{nnijkl}.
\label{eq:J_L_from_N}
\end{equation}
When $\Omega^c_i = 0$, Eq.~\eqref{eq:Q_rans_compact} reduces to the transport equation derived by Kassinos~\cite{kassinos1995structure} for the transport equation of $\boldsymbol{Q}$ without frame rotation. Eq.~\eqref{eq:Q_rans_compact} is the central RANS equation considered in this paper. The left-hand side of Eq.~\eqref{eq:Q_rans_compact} is closed in terms of $Q_{ijk}$, since $D_{ij}$ follows from Eq.~\eqref{eq:Q_to_RD}, whereas the terms on the right-hand side involve $M_{ijkl}$, $J_{ijklm}$, and $L_{ijkl}$ and must be modeled. 
\section{Methods}
\label{sec:methods}
The unclosed tensors $M_{ijkl}$, $L_{ijkl}$, and $J_{ijklm}$ in the $Q_{ijk}$ transport equation are to be modeled as functions of the turbulence structure tensors $R_{ij}$, $D_{ij}$, and $Q^*_{ijk}$. This section introduces tools for constructing these closure models, based on the core requirement that a closure model cannot depend on the orientation or handedness of the coordinate system. This property is known as \emph{equivariance} under the orthogonal group $\mathrm{O(3)}$. The orthogonal group $\mathrm{O(3)}$ is the set of real $3\times 3$ matrices that preserve the Euclidean inner product, $\mathrm{O(3)} = \left\{ \boldsymbol{g} \in \mathbb{R}^{3\times 3} : \boldsymbol{g}\boldsymbol{g}^T = \boldsymbol{g}^T\boldsymbol{g} = \boldsymbol{I} \right\}$. It consists of the proper rotations, for which $\det \boldsymbol{g} = +1$, and the improper transformations, for which $\det \boldsymbol{g} = -1$ and which are rotations composed with a reflection. The proper rotations alone form the subgroup $\mathrm{SO(3)}$.

An element $\boldsymbol{g} \in \mathrm{O(3)}$ acts on a tensor $\boldsymbol{T}$ of order $n$ by transforming each index,
\begin{equation}
(\boldsymbol{g} \cdot \boldsymbol{T})_{i_1 \cdots i_n} = (\det \boldsymbol{g})^{p}\, g_{i_1 j_1} \cdots g_{i_n j_n}\, T_{j_1 \cdots j_n},
\label{eq:action}
\end{equation}
where $p = 0$ if $\boldsymbol{T}$ is a true tensor and $p = 1$ if $\boldsymbol{T}$ is a pseudotensor. True tensors and pseudotensors transform identically under proper rotations and differ by a sign under improper transformations. Of the tensors identified to be relevant from $\S\ref{sec:Q_transport}$, $R_{ij}$, $D_{ij}$, $M_{ijkl}$, and $L_{ijkl}$ are true tensors, whereas $Q^*_{ijk}$ and $J_{ijklm}$ are pseudotensors, which is evident from the $\epsilon_{ijk}$ in their definitions Eq.~\eqref{eq:Q_from_phi}, and Eq.~\eqref{eq:J_L_from_N} respectively. 

A tensor-valued function $\boldsymbol{F}$ of tensor arguments $\boldsymbol{A}, \boldsymbol{B}, \ldots$ is equivariant under $\mathrm{O(3)}$ if transforming its arguments is equivalent to transforming its value,
\begin{equation}
\boldsymbol{F}(\boldsymbol{g} \cdot \boldsymbol{A},\, \boldsymbol{g} \cdot \boldsymbol{B},\, \ldots) = \boldsymbol{g} \cdot \boldsymbol{F}(\boldsymbol{A}, \boldsymbol{B}, \ldots) \quad \text{for all } \boldsymbol{g} \in \mathrm{O(3)},
\label{eq:equivariance}
\end{equation}
where each argument and the value of $\boldsymbol{F}$ transform according to Eq.~\eqref{eq:action} with their own order and their own value of $p$. A function $F$ whose value is a true scalar is unaffected by the action on its value, so the right-hand side reduces to $F(\boldsymbol{A}, \boldsymbol{B}, \ldots)$ and $F$ is called an invariant. In the continuum mechanics literature, $\mathrm{O(3)}$-equivariant functions are known as isotropic tensor functions. Since the exact tensors $M_{ijkl}$, $L_{ijkl}$, and $J_{ijklm}$ transform according to Eq.~\eqref{eq:action} under a change of coordinate frame, a model that expresses them as functions of $R_{ij}$, $D_{ij}$, and $Q^*_{ijk}$ is consistent only if it satisfies Eq.~\eqref{eq:equivariance}. 

\begin{remark}[Improper transformations]
\label{rem:so3_to_o3}
The inversion $-\boldsymbol{I}$ leaves even-order true tensors and odd-order pseudotensors unchanged, so it acts trivially on all of the tensors considered here. Since every improper transformation is a proper rotation composed with the inversion, equivariance under $\mathrm{O(3)}$ is equivalent to equivariance under $\mathrm{SO(3)}$ for the present closures. 
\end{remark}

Equivariance has long been used to construct closures in turbulence modeling. The best known example is the general effective-viscosity hypothesis of Pope \cite{pope1975more}, in which the Reynolds stress anisotropy is written as a linear combination of ten basis tensors formed from the mean strain rate and rotation rate tensors, with coefficients that are functions of five scalar invariants. This representation rests on the theorems of Spencer and co-workers \cite{spencer1958theory} for isotropic functions of second-order tensors. The classical results used in turbulence modeling, are restricted to second-order tensors, whereas the closures required here involve arguments and values of order three to five. This restriction is the main obstacle to a systematic treatment of the higher-order tensors that arise in the present closure problem. Two tools remove it: (1) the irreducible Cartesian tensor decomposition, which splits each tensor into components that can be modeled independently, and (2) covariant modules over invariant rings, which provide the basis tensors and scalar invariants from which each equivariant function is built. These tools are developed in detail in a forthcoming paper~\cite{kommalapati_jmp}, to which we refer the reader for a full treatment.

\subsection{Irreducible Cartesian Decomposition}
Higher-order tensors have complicated index symmetries and trace relations. For example, $M_{ijkl}$ is symmetric under exchange of its first two indices and of its last two indices, but not under exchange of its second and third indices. Its traces satisfy $M_{iikl} = D_{kl}$ and $M_{ijkk} = R_{ij}$. Any model of $\boldsymbol{M}$ must satisfy the same index symmetries and trace constraints.

To model such tensors systematically, we first separate out the constraints imposed by traces and index permutations. This is done using \emph{harmonic tensors}, which are totally symmetric and traceless. The space of harmonic tensors of order $n$ is denoted $\mathbb{H}^n$. It is a classical result that the space $\mathbb{T}^n$ of general tensors of order $n$ decomposes under the natural action of $\mathrm{SO(3)}$ into irreducible tensor spaces. This is known as the harmonic decomposition,
\begin{equation}
\mathbb{T}^n \simeq \bigoplus_{k=0}^{n} c_k\, \mathbb{H}^k ,
\label{eq:harmonicdecomp}
\end{equation}
where $c_k$ is the multiplicity of $\mathbb{H}^k$. From the point of view of representation theory, the harmonic decomposition is the decomposition of a space of Cartesian tensors into irreducible representations of $\mathrm{SO(3)}$. It is therefore also called the 
irreducible decomposition of Cartesian tensors. 
The harmonic decompositions of the tensors considered here, namely $\boldsymbol{R}$, $\boldsymbol{D}$, $\boldsymbol{Q}$, $\boldsymbol{Q}^*$, $\boldsymbol{M}$, $\boldsymbol{L}$, and $\boldsymbol{J}$, yield several insights, which are described next.

\subsubsection{Reynolds stress, Dimensionality and Stropholysis tensors}

We begin with the simplest structure tensors, the Reynolds stress and dimensionality tensors. Both are symmetric and they have the same trace,
\begin{equation}
    R_{ij} = R_{ji}, \quad D_{ij} = D_{ji}, \quad R_{ii} = D_{ii} = q^2.
\end{equation}
This follows directly from their definitions in Eq.~\eqref{eq:R_from_phi}, and Eq.~\eqref{eq:D_from_phi}. Both therefore belong to the space of symmetric second-order tensors, whose harmonic decomposition is $\mathbb{H}^2 \oplus \mathbb{H}^0$. Explicitly,
\begin{equation}
    R_{ij} = \underbrace{R^h_{ij}}_{\mathbb{H}^2} + \underbrace{\tfrac{1}{3}\, q^2 \delta_{ij}}_{\mathbb{H}^0}, \quad
    D_{ij} = \underbrace{D^h_{ij}}_{\mathbb{H}^2} + \underbrace{\tfrac{1}{3}\, q^2 \delta_{ij}}_{\mathbb{H}^0},
    \label{eq:RD_harmonic}
\end{equation}
where the superscript $h$ denotes the harmonic projection of a tensor. \emph{The harmonic projection $\boldsymbol{R}^h$ is the unnormalized Reynolds stress anisotropy}, and $\boldsymbol{D}^h$ is likewise the unnormalized dimensionality anisotropy.

The $\boldsymbol{Q}$ tensor, stropholysis, $\boldsymbol{Q}^*$ are order $3$ pseudo tensors defined in Eq.~\eqref{eq:Q_from_phi}, and Eq.~\eqref{eq:Q_to_Qstar}. $\boldsymbol{Q}$ has no index symmetries but the bi-traces of $\boldsymbol{Q}$ are 0 (in the homogeneous limit): 
\begin{equation}
    Q_{iik} = Q_{iki} = Q_{kii} = 0, \quad Q_{iik}^* = 0.
\end{equation}
Using the trace relations above and Eq.~\eqref{eq:Q_to_RD} from earlier, the harmonic decomposition of $\boldsymbol{Q}$ can be written as,
$\boldsymbol{Q} \in \mathbb{H}^3 \oplus 2\,\mathbb{H}^2 \oplus \mathbb{H}^0$. Explicitly, it can be written as, 
\begin{equation}
Q_{ijk} = \underbrace{-\tfrac{1}{6}\, q^2 \epsilon_{ijk}}_{\mathbb{H}^0}
+ \underbrace{\tfrac{1}{3} \left( \epsilon_{ikm} R^h_{mj} - \epsilon_{kjm} R^h_{mi} \right)}_{\mathbb{H}^2}
+ \underbrace{\tfrac{1}{3} \left( \epsilon_{jim} D^h_{mk} - \epsilon_{kjm} D^h_{mi} \right)}_{\mathbb{H}^2}
+ \underbrace{Q^*_{ijk}}_{\mathbb{H}^3} .
\label{eq:Q_harmonic}
\end{equation}
The stropholysis tensor is the harmonic projection of $\boldsymbol{Q}$, that is, $\boldsymbol{Q}^* = \boldsymbol{Q}^h$. Just as $\boldsymbol{R}^h$ and $\boldsymbol{D}^h$ describe the anisotropy of $\boldsymbol{R}$ and $\boldsymbol{D}$, $\boldsymbol{Q}^*$ describes the anisotropy of $\boldsymbol{Q}$. The harmonic decomposition follows exactly from tensor identities, and no approximation is made in its derivation. Evolving $\boldsymbol{Q}$ is therefore not only a compact way (see $\S$\ref{sec:Q_transport}) to evolve $\boldsymbol{R}$, $\boldsymbol{D}$, and $\boldsymbol{Q}^*$, but also a minimal one, since $\boldsymbol{Q}$ contains no components beyond these.

The harmonic decompositions of the turbulence structure tensors show that the modeling input variables for the unclosed tensors, $\{\boldsymbol{R}, \boldsymbol{D}, \boldsymbol{Q}^*\}$, can be replaced equivalently by the set of harmonic tensors $\{q^2, \boldsymbol{R}^h, \boldsymbol{D}^h, \boldsymbol{Q}^h\}$.

\subsubsection{The unclosed M, L and J tensors}

The analysis will now focus on the unclosed tensors. The order 4 $\boldsymbol{M}$ tensor has the following index symmetries and trace conditions which directly follow from its definition in Eq.~\eqref{eq:M_from_phi}. 
\begin{align}
    M_{ijkl} = M_{jikl} = M_{ijlk} = M_{jilk},\\
    M_{ijjk} = 0, \\
    M_{iikl} = D_{kl}, \quad M_{ijkk} = R_{ij}, \quad \epsilon_{inr}M_{rjnk} = Q_{ijk}.
\end{align}
The harmonic decomposition of is: $\boldsymbol{M} \in \mathbb{H}^4 \oplus \mathbb{H}^3 \oplus 2\mathbb{H}^2 \oplus \mathbb{H}^0$. The decomposition of $\boldsymbol{M}$ in terms of the structure tensors\cite{kassinos1995structure} is
\begin{equation}
\begin{aligned}
M_{ijkl} = {} & M_{(ijkl)}
+ \tfrac{1}{2} \left( \epsilon_{mkj} Q^*_{mil} - \epsilon_{mil} Q^*_{mkj} \right) \\
& + \tfrac{1}{6} \big[ \left( \delta_{il}\delta_{jk} + \delta_{ik}\delta_{lj} - 2\,\delta_{ij}\delta_{kl} \right) q^2
+ 3 \left( \delta_{kl} R_{ij} + \delta_{ij} D_{kl} \right)
+ \left( \delta_{kl} D_{ij} + \delta_{ij} R_{kl} \right) \\
& \quad - \delta_{il} (R_{kj} + D_{kj}) - \delta_{kj} (R_{il} + D_{il})
- \delta_{ik} (R_{lj} + D_{lj}) - \delta_{lj} (R_{ki} + D_{ki}) \big] ,
\end{aligned}
\label{eq:M_KR}
\end{equation}
where $M_{(ijkl)}$ is the totally symmetric part of $\boldsymbol{M}$. Expanding the traces of $M_{(ijkl)}$, substituting Eq.~\eqref{eq:RD_harmonic}, and collecting terms gives the harmonic decomposition, 
\begin{equation}
\begin{aligned}
M_{ijkl} = {} & \underbrace{M^h_{ijkl}}_{\mathbb{H}^4}
+ \underbrace{\tfrac{1}{2} \left( \epsilon_{mkj} Q^h_{mil} - \epsilon_{mil} Q^h_{mkj} \right)}_{\mathbb{H}^3} \\
& + \underbrace{\tfrac{11}{21}\, \delta_{kl} R^h_{ij} + \tfrac{4}{21}\, \delta_{ij} R^h_{kl}
- \tfrac{1}{7} \left( \delta_{ik} R^h_{jl} + \delta_{il} R^h_{jk} + \delta_{jk} R^h_{il} + \delta_{jl} R^h_{ik} \right)}_{\mathbb{H}^2} \\
& + \underbrace{\tfrac{11}{21}\, \delta_{ij} D^h_{kl} + \tfrac{4}{21}\, \delta_{kl} D^h_{ij}
- \tfrac{1}{7} \left( \delta_{ik} D^h_{jl} + \delta_{il} D^h_{jk} + \delta_{jk} D^h_{il} + \delta_{jl} D^h_{ik} \right)}_{\mathbb{H}^2} \\
& + \underbrace{q^2 \left[ \tfrac{2}{15}\, \delta_{ij}\delta_{kl} - \tfrac{1}{30} \left( \delta_{ik}\delta_{jl} + \delta_{il}\delta_{jk} \right) \right]}_{\mathbb{H}^0} .
\end{aligned}
\label{eq:M_harmonic}
\end{equation}
Here, $\boldsymbol{M}^h$ is the harmonic projection of $\boldsymbol{M}$ and therefore
$\boldsymbol{M} \in \mathbb{H}^4 \oplus \mathbb{H}^3 \oplus 2\,\mathbb{H}^2 \oplus \mathbb{H}^0$\footnote{The harmonic spaces that appear in the decomposition of a tensor, and their multiplicities, can be determined a priori from the Clebsch-Gordan decomposition rules~\cite{zou2001orthogonal}. This provides an independent check on an explicit harmonic decomposition.}. The harmonic decomposition of $\boldsymbol{M}$ shows \emph{the necessity of the turbulence structure tensors in modeling the rapid pressure-strain rate term}. The tensors $\boldsymbol{D}^h$ and $\boldsymbol{Q}^*$ enter $\boldsymbol{M}$ exactly and are independent of the Reynolds stress, so models of $\boldsymbol{M}$ in terms of the Reynolds stress alone are fundamentally insufficient. The decomposition also shows that, once the index symmetries and traces are accounted for, the only term that requires modeling is the harmonic projection $\boldsymbol{M}^h$. Conversely, substituting any harmonic tensor of order four for $\boldsymbol{M}^h$ in Eq.~\eqref{eq:M_harmonic} yields a model that satisfies all of the symmetry and trace constraints. In particular, setting $\boldsymbol{M}^h = \boldsymbol{0}$ recovers the general linear model of Kassinos and Reynolds~\cite{kassinos1995structure}, which reduces to the LRR and IP models when $\boldsymbol{Q}^*$ is neglected and $\boldsymbol{D}^h$ is taken proportional to $\boldsymbol{R}^h$. General linear models thus arise naturally from the harmonic decomposition. 

The problem of modeling $\boldsymbol{M}(\boldsymbol{R}, \boldsymbol{D}, \boldsymbol{Q}^*)$, with its complicated symmetry and trace constraints, is thus recast in the simpler form $\boldsymbol{M}^h(q^2, \boldsymbol{R}^h, \boldsymbol{D}^h, \boldsymbol{Q}^h)$, in which every input and output is a harmonic tensor and no further symmetry or trace constraints need to be imposed. This simplification shall now be considered for remaining unclosed $\boldsymbol{L}$ and $\boldsymbol{J}$ tensors. 

The tensor $\boldsymbol{L}$ is totally symmetric by definition, as seen in Eq.~\eqref{eq:J_L_from_N},
\begin{equation}
    L_{ijkl} = L_{jikl} = L_{ikjl} = L_{ijlk}; \quad L_{iikl} = D_{kl} .
\end{equation}
where the three exchanges of adjacent indices generate all $24$ permutations of the indices. Its trace is the dimensionality tensor. 
The decomposition of $\boldsymbol{L}$ in terms of the structure tensors is given by Kassinos and Reynolds~\cite{kassinos1995structure}, from which the harmonic decomposition follows as
\begin{equation}
\begin{aligned}
    L_{ijkl} = {} & \underbrace{L^h_{ijkl}}_{\mathbb{H}^4}
    + \underbrace{\tfrac{1}{7} \left( \delta_{ij} D^h_{kl} + \delta_{kl} D^h_{ij} + \delta_{ik} D^h_{jl}
    + \delta_{jl} D^h_{ik} + \delta_{il} D^h_{jk} + \delta_{jk} D^h_{il} \right)}_{\mathbb{H}^2} \\
    & + \underbrace{\tfrac{1}{15}\, q^2 \left( \delta_{ij}\delta_{kl} + \delta_{ik}\delta_{jl} + \delta_{il}\delta_{jk} \right)}_{\mathbb{H}^0} .
\end{aligned}
\label{eq:L_harm_decomp}
\end{equation}
Therefore $\boldsymbol{L} \in \mathbb{H}^4 \oplus \mathbb{H}^2 \oplus \mathbb{H}^0$. Since the lower-order components are determined by $q^2$ and $\boldsymbol{D}^h$, the closure of $\boldsymbol{L}$ reduces to modeling its harmonic projection $\boldsymbol{L}^h$. Similar to $\boldsymbol{M}$, the general linear model for $\boldsymbol{L}$ can be derived by setting $\boldsymbol{L}^h \rightarrow 0$. 

The tensor $\boldsymbol{J}$ is symmetric in its last three indices,
\begin{equation}
    J_{ijklm} = J_{ijlkm} = J_{ijkml} ,
\end{equation}
and its traces satisfy
\begin{equation}
    J_{iiklm} = 0, \quad J_{ijjlm} = 0, \quad J_{ijilm} = 0, \quad J_{ijkll} = Q_{ijk} .
    \label{eq:J_traces}
\end{equation}
Its part antisymmetric in the first two indices is fixed by $\boldsymbol{L}$ through $J_{ijklm} - J_{jiklm} = -\epsilon_{ijn} L_{nklm}$. 
The harmonic decomposition of a general fifth-order tensor was recently given by Bonvicini~\cite{bonvicini_irreducible_2024}. We use it here to derive the harmonic decomposition of $\boldsymbol{J}$. Let $\mathcal{S}[\,\cdot\,]$ denote the average over the two orderings of $(i,j)$ and, independently, the six orderings of $(k,l,m)$. The harmonic decomposition of $\boldsymbol{J}$ is then
\begin{equation}
\begin{aligned}
J_{ijklm} = {} & \underbrace{J^h_{ijklm}}_{\mathbb{H}^5}
+ \underbrace{-\tfrac{1}{2}\, \epsilon_{ijn} L^h_{nklm}
+ \tfrac{6}{5}\, \mathcal{S}\big[ \epsilon_{ikn} \big( M^h_{njlm} + \tfrac{1}{2} L^h_{njlm} \big) \big]}_{2\,\mathbb{H}^4} \\
& + \underbrace{\mathcal{S}\big[ \delta_{kl} Q^*_{ijm} - \delta_{ik} Q^*_{jlm} + \tfrac{1}{3}\, \delta_{ij} Q^*_{klm} \big]}_{\mathbb{H}^3} \\
& \underbrace{\begin{aligned}
& - \tfrac{1}{14}\, \epsilon_{ijn} \big( \delta_{nk} D^h_{lm} + \delta_{nl} D^h_{km} + \delta_{nm} D^h_{kl}
+ \delta_{kl} D^h_{nm} + \delta_{km} D^h_{nl} + \delta_{lm} D^h_{nk} \big) \\
& + \tfrac{1}{7}\, \mathcal{S}\big[ 3\, \epsilon_{ikn} \big( R^h_{nj} + \tfrac{1}{2} D^h_{nj} \big) \delta_{lm}
- \epsilon_{ikn} \big( R^h_{nl} + \tfrac{1}{2} D^h_{nl} \big) \delta_{jm} \big]
\end{aligned}}_{2\,\mathbb{H}^2} \\
& \underbrace{- \tfrac{1}{30}\, q^2 \left( \epsilon_{ijk} \delta_{lm} + \epsilon_{ijl} \delta_{km} + \epsilon_{ijm} \delta_{kl} \right)}_{\mathbb{H}^0} ,
\end{aligned}
\label{eq:J_harm_decomp}
\end{equation}
where $\boldsymbol{J}^h$ is the harmonic projection of $\boldsymbol{J}$,
\begin{equation}
    J^h_{ijklm} = J_{(ijklm)} - \tfrac{1}{3}\, \delta_{(ij} Q^*_{klm)} ,
\end{equation}
and parentheses around indices denote symmetrization over all enclosed indices. Therefore
\begin{equation}
    \boldsymbol{J} \in \mathbb{H}^5 \oplus 2\,\mathbb{H}^4 \oplus \mathbb{H}^3 \oplus 2\,\mathbb{H}^2 \oplus \mathbb{H}^0. 
\end{equation}
No copy of $\mathbb{H}^1$ appears. The components of order three and lower are determined by $q^2$, $\boldsymbol{R}^h$, $\boldsymbol{D}^h$, and $\boldsymbol{Q}^*$, and the two components of order four by $\boldsymbol{M}^h$ and $\boldsymbol{L}^h$. The only new quantity that requires modeling is therefore the harmonic projection $\boldsymbol{J}^h$, although the accuracy of the closure for $\boldsymbol{J}$ also depends on that of the closures for $\boldsymbol{M}$ and $\boldsymbol{L}$.

In summary, the closure of the tensors $\boldsymbol{M}$, $\boldsymbol{L}$, and $\boldsymbol{J}$ as functions of $\boldsymbol{R}$, $\boldsymbol{D}$, and $\boldsymbol{Q}^*$ reduces to modeling their harmonic projections,
\begin{equation}
    \boldsymbol{M}^h(q^2, \boldsymbol{R}^h, \boldsymbol{D}^h, \boldsymbol{Q}^h), \qquad
    \boldsymbol{L}^h(q^2, \boldsymbol{R}^h, \boldsymbol{D}^h, \boldsymbol{Q}^h), \qquad
    \boldsymbol{J}^h(q^2, \boldsymbol{R}^h, \boldsymbol{D}^h, \boldsymbol{Q}^h) .
    \label{eq:harmonic_closures}
\end{equation}
Once these three functions are specified, the $Q_{ijk}$ transport equation is closed, which completes the RANS model in the RDT limit.

\subsection{Covariant Modules}
\label{subsec:methods_cov_module}
All of the closures in Eq.~\eqref{eq:harmonic_closures} are harmonic tensor-valued functions of harmonic tensor arguments. The tools and the associated software of Kommalapati et al.~\cite{kommalapati_jmp} generate complete, minimal, degree bounded $\mathrm{O(3)}$-equivariant polynomial tensor functions between harmonic tensor inputs and outputs, and are therefore directly applicable. Only the results needed here are summarized.

Let $\boldsymbol{T} \in \mathbb{H}^n$ be modeled as a function of the harmonic tensors $\boldsymbol{A}_1, \ldots, \boldsymbol{A}_k$, with $\boldsymbol{A}_b \in \mathbb{H}^{n_b}$. A general polynomial function that is equivariant in the sense of Eq.~\eqref{eq:equivariance} can be written as
\begin{equation}
    \boldsymbol{T}(\boldsymbol{A}_1, \ldots, \boldsymbol{A}_k)
    = \sum_{a=1}^{\gamma} C_a(\lambda_1, \ldots, \lambda_m)\, \boldsymbol{B}_a(\boldsymbol{A}_1, \ldots, \boldsymbol{A}_k) ,
    \label{eq:model_ansatz}
\end{equation}
where the $\boldsymbol{B}_a \in \mathbb{H}^n$ are basis tensors formed from the inputs (for example, the harmonic projection of $\boldsymbol{R}^h \otimes \boldsymbol{D}^h$), the $\lambda_1, \ldots, \lambda_m$ are joint invariants of the inputs (for example, $\mathrm{tr}(\boldsymbol{R}^h \boldsymbol{D}^h)$), and the $C_a$ are scalar coefficient functions of these invariants.

As an example, the simplest nonlinear closures for $\boldsymbol{M}^h$, $\boldsymbol{L}^h$, and $\boldsymbol{J}^h$ are constructed here from Eq.~\eqref{eq:model_ansatz}. Invariants and basis tensors are classified by their degree, which is their polynomial degree in the components of the input tensors. Since no input tensor has order higher than three, no basis tensor of degree one exists in $\mathbb{H}^4$ or $\mathbb{H}^5$, and degree two is the lowest degree at which the three closures are nonzero.

All three closures have the same inputs and therefore share the same invariants. Up to degree two, these are
\begin{equation}
    \lambda_1 = R^h_{ij} R^h_{ij}, \quad
    \lambda_2 = D^h_{ij} D^h_{ij}, \quad
    \lambda_3 = R^h_{ij} D^h_{ij}, \quad
    \lambda_4 = Q^h_{ijk} Q^h_{ijk} .
    \label{eq:deg_2_invariants}
\end{equation}
The tensors $\boldsymbol{M}^h$ and $\boldsymbol{L}^h$ both belong to $\mathbb{H}^4$ and are built from the same six basis tensors of degree two,
\begin{align}
    M^h_{ijkl} = {} & C^{M}_1 \big( R^h_{ij} R^h_{kl} \big)^h + C^{M}_2 \big( R^h_{ij} D^h_{kl} \big)^h
    + C^{M}_3 \big( D^h_{ij} D^h_{kl} \big)^h + C^{M}_4 \big( Q^h_{ijn} Q^h_{nkl} \big)^h \notag \\
    & + C^{M}_5 \big( \epsilon_{ipn} R^h_{pj} Q^h_{nkl} \big)^h + C^{M}_6 \big( \epsilon_{ipn} D^h_{pj} Q^h_{nkl} \big)^h ,
    \label{eq:deg_2_model_M} \\
    L^h_{ijkl} = {} & C^{L}_1 \big( R^h_{ij} R^h_{kl} \big)^h + C^{L}_2 \big( R^h_{ij} D^h_{kl} \big)^h
    + C^{L}_3 \big( D^h_{ij} D^h_{kl} \big)^h + C^{L}_4 \big( Q^h_{ijn} Q^h_{nkl} \big)^h \notag \\
    & + C^{L}_5 \big( \epsilon_{ipn} R^h_{pj} Q^h_{nkl} \big)^h + C^{L}_6 \big( \epsilon_{ipn} D^h_{pj} Q^h_{nkl} \big)^h, 
    \label{eq:deg_2_model_L}
\end{align}
while $\boldsymbol{J}^h \in \mathbb{H}^5$ is modeled as
\begin{equation}
    J^h_{ijklm} = C^{J}_1 \big( R^h_{ij} Q^h_{klm} \big)^h + C^{J}_2 \big( D^h_{ij} Q^h_{klm} \big)^h .
    \label{eq:deg_2_model_J}
\end{equation}
The coefficients $C^{M}_a$, $C^{L}_a$, and $C^{J}_a$ are functions of $\lambda_1, \ldots, \lambda_4$ and are learned separately from data using simple neural networks for each tensor. The harmonic projection $(\,\cdot\,)^h$ of a general tensor $\boldsymbol{T}$ of order four or five is obtained from its totally symmetric part $\boldsymbol{S}$ by removing the traces~\cite{toth2022efficient},
\begin{align}
    T^h_{ijkl} &= S_{ijkl} - \tfrac{6}{7}\, \delta_{(ij} S_{kl)nn} + \tfrac{3}{35}\, \delta_{(ij} \delta_{kl)} S_{nnpp} , \\
    T^h_{ijklm} &= S_{ijklm} - \tfrac{10}{9}\, \delta_{(ij} S_{klm)nn} + \tfrac{5}{21}\, \delta_{(ij} \delta_{kl} S_{m)nnpp} ,
\end{align}
where parentheses denote symmetrization over the enclosed free indices. The degree-two models above serve only as an illustration. Invariants and basis tensors of higher degree are generated systematically with the software of Kommalapati et al.~\cite{kommalapati_jmp}, and such higher-degree models are used for the results presented in Section~\ref{sec:results}.

\begin{remark}[Training data]
\label{rem:data}
The coefficient functions in the closure models of \S\ref{sec:methods} are learned from data. The required tensors, namely the extended state variables $\boldsymbol{R}$, $\boldsymbol{D}$, and $\boldsymbol{Q}^h$ and the unclosed tensors $\boldsymbol{M}$, $\boldsymbol{L}$, and $\boldsymbol{J}$, are computed from numerical solutions of the RDT equations for the velocity spectrum tensor given in \S\ref{sec:Q_transport}. Because the RDT evolution is scale invariant, these equations are solved on a single spherical shell of wavevectors, at a set of quadrature points known as a spherical design. The mean velocity gradient tensor $\boldsymbol{G}$ and the frame rotation vector $\boldsymbol{\Omega}^{\mathrm{c}}$ are sampled to produce an ensemble of $1024$ cases that covers a wide range of anisotropies. The dataset and the software used to generate it are described in a separate paper in preparation~\cite{kommalapati_jcp_2026}. Further details regarding training are available in Appendix~\ref{apx:model_architectures}. 
\end{remark}
\section{Results}
\label{sec:results}

This section evaluates the closure models of \S\ref{sec:methods} in three steps. All results use the RDT dataset of Kommalapati et al.~\cite{kommalapati_jcp_2026}, which spans randomly sampled mean deformations and frame rotations. First, \S\ref{subsec:rdt_data_vis} visualizes the range of anisotropy states covered by the training data. Next, \S\ref{subsec:apriori_MLJ_errors} assesses the closures for $\boldsymbol{M}^h$, $\boldsymbol{L}^h$, and $\boldsymbol{J}^h$ a priori. Finally, in an a posteriori test, \S\ref{subsec:cannonical_results} solves the $Q_{ijk}$ transport equation (Eq.~\eqref{eq:Q_rans_compact}) with the learned closures and compares the solutions against numerical RDT for a set of canonical homogeneous deformations.

\subsection{RDT training dataset and realizability of invariants}
\label{subsec:rdt_data_vis}
\begin{figure}[htbp]
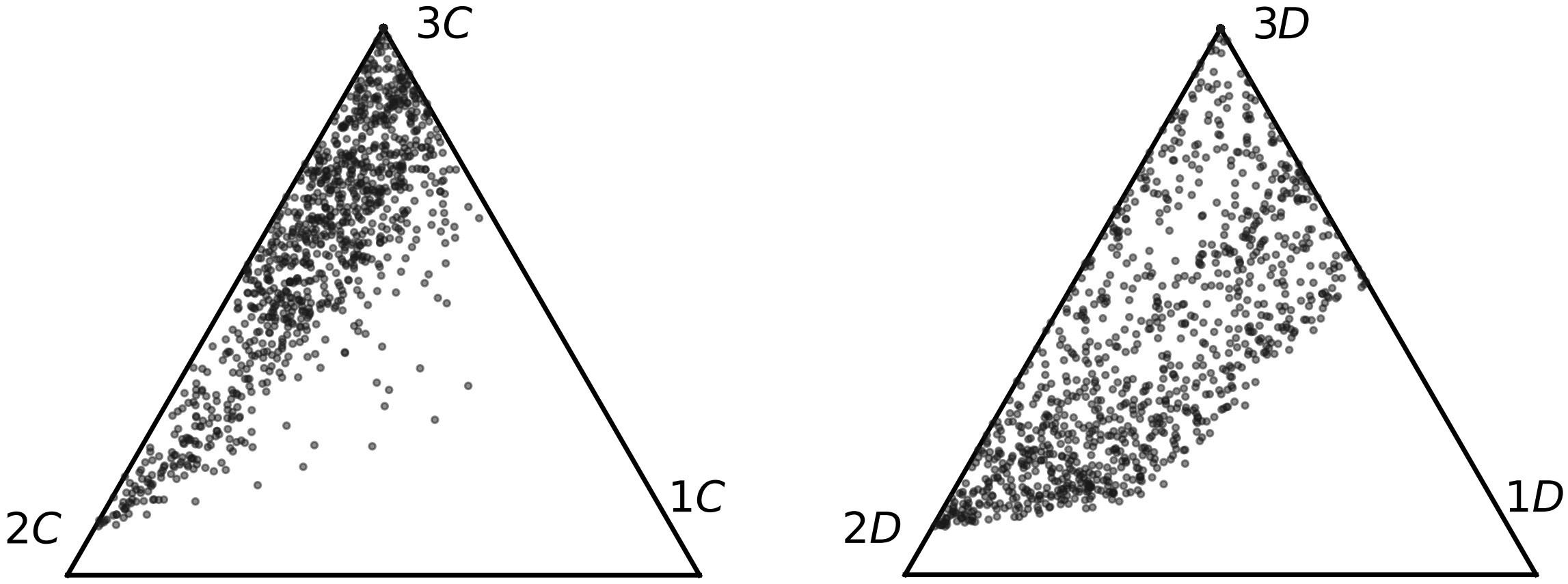

  \centering
  \begin{subfigure}[b]{0.48\textwidth}
    \centering
    \includesvg[width=\textwidth]{figs/anisotropy_plot_lrg_ml_Rij.svg}
    \caption{$\boldsymbol{R}^h$ anisotropy spread}
    \label{fig:bary_b}
  \end{subfigure}
  \hfill
  \begin{subfigure}[b]{0.48\textwidth}
    \centering
    \includesvg[width=\textwidth]{figs/anisotropy_plot_lrg_ml_Dij.svg}
    \caption{$\boldsymbol{D}^h$ anisotropy spread}
    \label{fig:bary_y}
  \end{subfigure}
  \caption{Barycentric maps of the training data.}
  \label{fig:barycentric_maps_RD}
\end{figure}

The training data are generated by randomly sampling the mean velocity gradient and the frame rotation vector~\cite{kommalapati_jcp_2026}. We characterize the spread of the dataset by the anisotropy of the structure tensors $\boldsymbol{R}^h$, $\boldsymbol{D}^h$ and $\boldsymbol{Q}^h$. The anisotropy of $\boldsymbol{R}^h$ and $\boldsymbol{D}^h$ is well studied in terms of their eigenvalues. Both tensors are symmetric and positive semidefinite with trace $q^2 = R^h_{kk} = D^h_{kk}$, so the eigenvalues of the normalized tensors
\begin{equation}
  b_{ij} = \frac{R^h_{ij}}{q^2}, \qquad y_{ij} = \frac{D^h_{ij}}{q^2}
\end{equation}
satisfy
\begin{equation}
  \lambda_1 \ge \lambda_2 \ge \lambda_3 \ge 0, \qquad \lambda_1 + \lambda_2 + \lambda_3 = 1 .
  \label{eq:realizability_RD}
\end{equation}
Realizability therefore reduces to linear constraints on the eigenvalues, and the realizable states form a triangle. The barycentric map~\cite{emory2014visualizing} places each state at
\begin{equation}
  \boldsymbol{x} = (\lambda_1 - \lambda_2)\,\boldsymbol{x}_{1} + 2(\lambda_2 - \lambda_3)\,\boldsymbol{x}_{2} + 3\lambda_3\,\boldsymbol{x}_{3},
  \label{eq:barycentric}
\end{equation}
where the three weights are nonnegative and sum to one, and the vertices $\boldsymbol{x}_1$, $\boldsymbol{x}_2$ and $\boldsymbol{x}_3$ correspond to the one-, two- and three-component limiting states. The barycentric plots for the training data are shown in Fig. \ref{fig:barycentric_maps_RD}. 

No comparable visualization exists for $\boldsymbol{Q}^h$, to our knowledge. As an order-3 tensor, its anisotropy cannot be read from eigenvalues, so we characterize it through its $\mathrm{O(3)}$ invariants instead (which by Remark~\ref{rem:so3_to_o3} are also its $\mathrm{SO(3)}$ invariants). Define
\begin{equation}
  s_{ij} = Q^h_{ikl}Q^h_{jkl}, \qquad v_p = Q^h_{ijk}Q^h_{ijl}Q^h_{klp} .
\end{equation}
A minimal integrity basis for an order-3 harmonic tensor\cite{smith1997isotropic} is
\begin{equation}
\begin{aligned}
  I_2 &= Q^h_{ijk}Q^h_{ijk}, & I_4 &= s_{ij}s_{ij}, & I_6 &= v_i v_i, \\
  I_{10} &= Q^h_{ijk}v_i v_j v_k, & I_{15} &= \varepsilon_{ijk}\, v_i\, (s_{jl}v_l)\, (s_{km}s_{mn}v_n) .
\end{aligned}
\label{eq:Q_invariants}
\end{equation}
Bounds on these invariants would delimit the realizable region of $\boldsymbol{Q}^h$, in analogy with the barycentric triangle. Bounds for the full set are not yet available. As a first step, we show that the normalized quadratic invariant satisfies (see Appendix \ref{apx:Qs_realizability})
\begin{equation}
  0 \le \frac{Q^h_{ijk}Q^h_{ijk}}{q^4} \le \frac{1}{6} .
  \label{eq:Q_bound}
\end{equation}
This bound shall be treated as a measure of the anisotropic spread of the $\boldsymbol{Q}^h$. 
A histogram showing the distribution of the anisotropy of $\boldsymbol{Q}^h$ of the training data is shown below. 
\begin{figure}
    \centering
    \includesvg[width=0.48\textwidth]{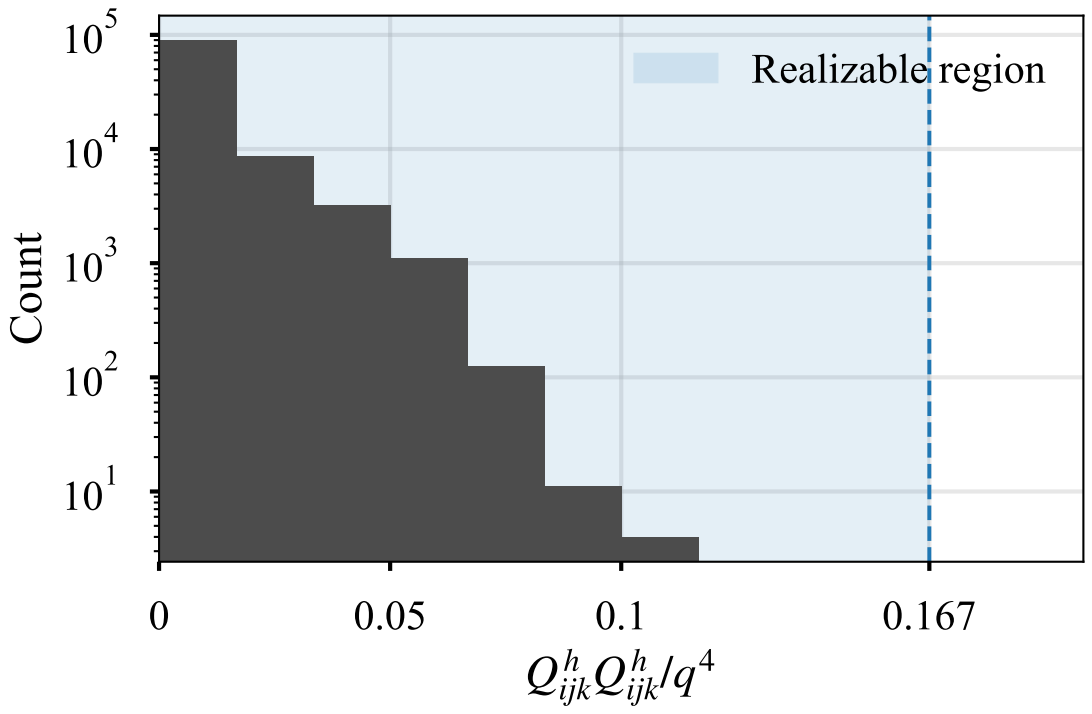}
    \caption{Stropholysis anisotropy spread in the training data}
    \label{fig:anisotropy_of_Qs}
\end{figure}
The plot also confirms that no sample violates the realizability bound in Eq.~\eqref{eq:Q_bound}. Equality in Eq.~\eqref{eq:Q_bound} requires the one-component, one-dimensional state, in which $\boldsymbol{b}$ and $\boldsymbol{y}$ both sit at the one-component vertices of their barycentric maps. No sample in Fig.~\ref{fig:barycentric_maps_RD} reaches these vertices, so the bound is also not attained for $\boldsymbol{Q}^{*}$. Since the ensembles span randomly sampled mean velocity gradients and frame rotations, this suggests that the one-component, one-dimensional limit is rarely approached in rapidly distorted homogeneous turbulence.
\begin{figure}[htbp]
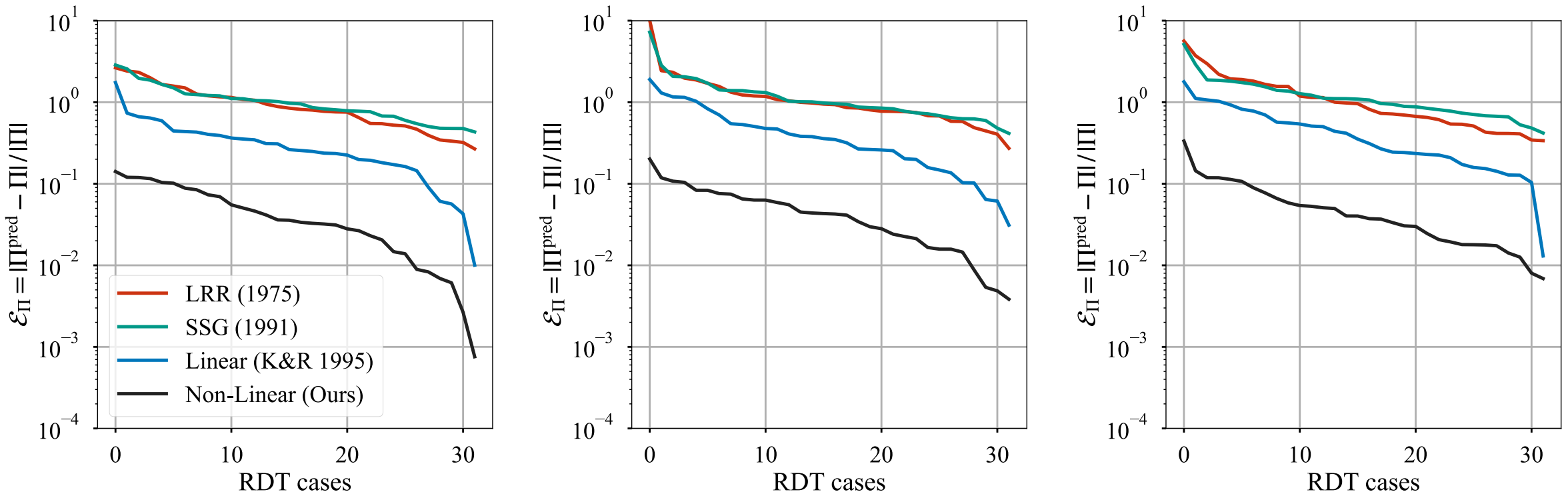

  \centering
  \begin{subfigure}[b]{0.32\textwidth}
    \centering
    \includesvg[width=\textwidth]{figs/can_v4/lrg_ml_tuning_v05_M_Pi_max_trim_St3}
    \caption{$St = 3$}
    \label{fig:Pi_apriori_St3}
  \end{subfigure}
  \hfill
  \begin{subfigure}[b]{0.32\textwidth}
    \centering
    \includesvg[width=\textwidth]{figs/can_v4/lrg_ml_tuning_v05_M_Pi_max_trim_St4}
    \caption{$St = 4$}
    \label{fig:Pi_apriori_St4}
  \end{subfigure}
  \hfill
  \begin{subfigure}[b]{0.32\textwidth}
    \centering
    \includesvg[width=\textwidth]{figs/can_v4/lrg_ml_tuning_v05_M_Pi_max_trim_St5}
    \caption{$St = 5$}
    \label{fig:Pi_apriori_St5}
  \end{subfigure}
  \caption{Per-case maximum error $\mathcal{E}_\Pi$, Eq.~\eqref{eq:pi_error}, in the rapid
  pressure-strain correlation on the held-out RDT test cases, for $St = 3$, $4$ and $5$. Cases are
  sorted in decreasing order of error. Non-Linear: the learned closure for the harmonic part of
  $\boldsymbol{M}$; Linear: the same decomposition with the harmonic part set to zero; LRR and SSG:
  the Launder-Reece-Rodi ($C_2 = 0.4$) and Speziale-Sarkar-Gatski models.}
  \label{fig:Pi_apriori}
\end{figure}

\subsection{A priori assessment of the closures}
\label{subsec:apriori_MLJ_errors}

The closures for $\boldsymbol{M}^h$, $\boldsymbol{L}^h$ and $\boldsymbol{J}^h$ are first tested a priori on 32 held-out cases for each maximum strain rate ($St = 3$, $4$ and $5$). For each case, the largest error over its time history is taken, and the cases are ranked by this worst-case error. Two different errors are examined here. The first is the error in the rapid pressure--strain tensor, compared against the linear model and the classical Launder-Reece-Rodi (LRR) and  Speziale-Sarkar-Gatski (SSG) models. The second is the error that the closures for $\boldsymbol{M}^h$, $\boldsymbol{L}^h$ and $\boldsymbol{J}^h$ introduce into the right-hand side of the $\boldsymbol{Q}$ transport equation. Because $\boldsymbol{L}$ and $\boldsymbol{J}$ appear only in this equation, they have no classical models, so their closures are compared against the linear models alone. The classical models are described in Appendix~\ref{apx:lrr_ip}, and the architecture and
training of the nonlinear models in Appendix~\ref{apx:model_architectures}.

\subsubsection{Rapid pressure-strain correlation}

Since LRR and SSG model the rapid pressure-strain correlation directly, rather than $\boldsymbol{M}$,
the closures for $\boldsymbol{M}$ are first compared through the relative error
\begin{equation}
  \mathcal{E}_\Pi = \frac{\|\boldsymbol{\Pi}^{\mathrm{pred}} - \boldsymbol{\Pi}\|}{\|\boldsymbol{\Pi}\|},
  \qquad \Pi_{ij} = 2\, G_{nm} \left( M_{imnj} + M_{jmni} \right),
  \label{eq:pi_error}
\end{equation}
where $G_{ij} = \partial \overline{U}_i / \partial x_j$ is the mean velocity gradient and
$\|\cdot\|$ is the Frobenius norm.

Figure~\ref{fig:Pi_apriori} shows the results. The learned non-linear closure gives a median error of about
4\% at all three values of $St$, and keeps the error below 10\% in more than 80\% of the cases.
Setting the harmonic part to zero raises the median error to between 26\% and 35\%. LRR and SSG give similar results and are considerably less accurate, with median errors of 83\% to 108\%
and worst-case errors of 260\% to 1000\%. For a typical case, these classical models therefore miss the rapid pressure-strain correlation by about its own magnitude. Relative to the learned
closure, the median error is larger by a factor of 7 to 9 for the linear baseline and by a factor of 22 to 28 for LRR and SSG. The error distribution of the learned closure has a long tail: its worst case grows from 14\% at $St = 3$ to 33\% at $St = 5$, while the median stays nearly constant, so the growth is confined to a few difficult cases.

\subsubsection{Closure terms in the transport equation for Q}

The rapid pressure-strain correlation is not by itself a term in Eq.~\eqref{eq:Q_rans_compact}, so, closure errors are calculated with respect to the production term to measure the errors introduces into the right hand side of the transfer equation. Writing
Eq.~\eqref{eq:Q_rans_compact} as
\begin{equation}
  \frac{\mathrm{d}Q_{ijk}}{\mathrm{d}t} = T^{0}_{ijk} + T^{M}_{ijk} + T^{L}_{ijk} + T^{J}_{ijk},
  \label{eq:Q_split}
\end{equation}
the terms are
\begin{equation}
\begin{aligned}
  T^{0}_{ijk} &= -G_{mk}Q_{ijm} - G_{jm}Q_{imk} - \left(\Omega_i + 2\Omega^c_i\right) D_{jk}
    - 2\epsilon_{jtm}\Omega^c_t Q_{imk}, \\
  T^{M}_{ijk} &= -\epsilon_{its}G_{sm}M_{jmtk} - \epsilon_{its}G_{mt}M_{jsmk}
    + \left(\Omega_t + 2\Omega^c_t\right) M_{itjk} + 2\Omega^c_t M_{ijtk}, \\
  T^{L}_{ijk} &= \left(\Omega_t + 2\Omega^c_t\right) L_{itjk}, \\
  T^{J}_{ijk} &= 2 S_{tm} \left( J_{ijktm} + J_{itmjk} \right),
\end{aligned}
\label{eq:closure_terms}
\end{equation}
where $S_{ij} = \tfrac{1}{2}\left(G_{ij} + G_{ji}\right)$ is the mean strain rate,
$\Omega_i = \epsilon_{ijk} G_{kj}$ the mean rotation and $\Omega^c_i$ the frame rotation. The term
$\boldsymbol{T}^{0}$ depends only on $\boldsymbol{Q}$ and $\boldsymbol{D}$ and needs no closure,
whereas $\boldsymbol{T}^{M}$, $\boldsymbol{T}^{L}$ and $\boldsymbol{T}^{J}$ contain the closed
tensors. The error of each closure is measured relative to the closure-free part,
\begin{equation}
  \mathcal{E}_X = \frac{\|\boldsymbol{T}^{X,\mathrm{pred}} - \boldsymbol{T}^{X}\|}
  {\|\boldsymbol{T}^{0}\|}, \qquad X \in \{M, L, J\}.
  \label{eq:q_error}
\end{equation}
Since $\boldsymbol{T}^{0}$ contains none of the closed tensors, it provides a scale that is
independent of the closures being assessed. Normalising each term by its own magnitude instead
would be ill-conditioned, since $\boldsymbol{T}^{L}$ vanishes without rotation and
$\boldsymbol{T}^{J}$ without strain. With a common denominator, the three errors are also directly
comparable, and by the triangle inequality their sum bounds the error in
$\mathrm{d}Q_{ijk}/\mathrm{d}t$ relative to $\|\boldsymbol{T}^{0}\|$. 

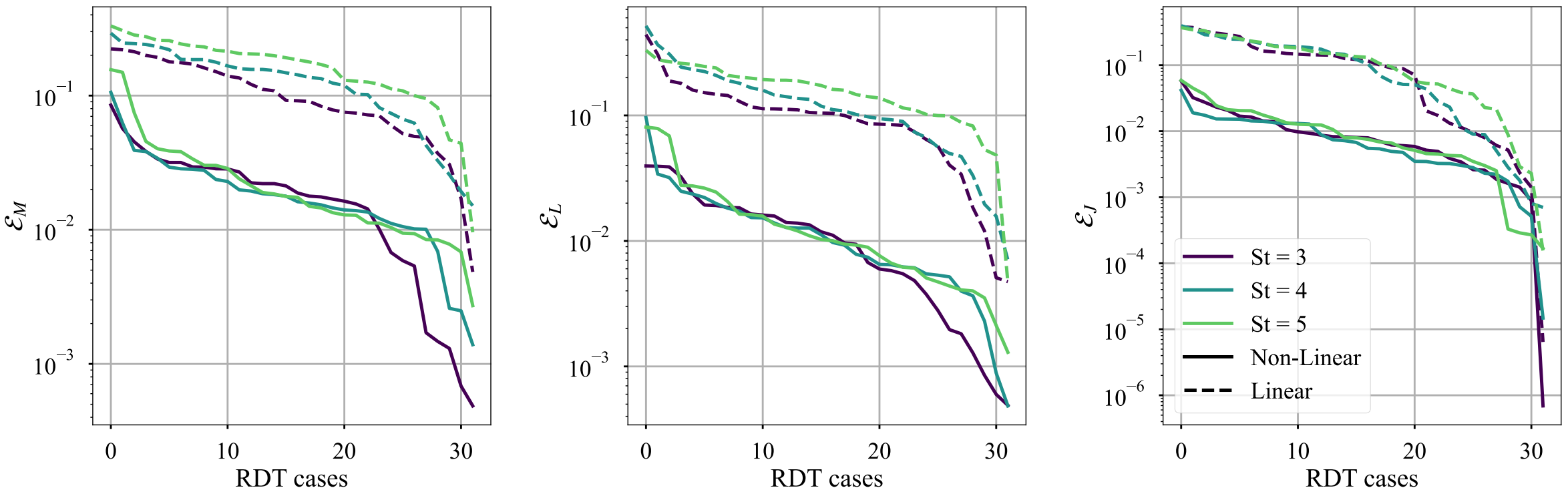
\begin{figure}[htbp]
  \centering
  \begin{subfigure}[b]{0.32\textwidth}
    \centering
    \includesvg[width=\textwidth]{figs/can_v4/lrg_ml_tuning_v05_M_q_rhs_max_trim_all_St}
    \caption{$\mathcal{E}_M$}
    \label{fig:MLJ_apriori_M}
  \end{subfigure}
  \hfill
  \begin{subfigure}[b]{0.32\textwidth}
    \centering
    \includesvg[width=\textwidth]{figs/can_v4/lrg_ml_tuning_v05_L_q_rhs_max_trim_all_St}
    \caption{$\mathcal{E}_L$}
    \label{fig:MLJ_apriori_L}
  \end{subfigure}
  \hfill
  \begin{subfigure}[b]{0.32\textwidth}
    \centering
    \includesvg[width=\textwidth]{figs/can_v4/lrg_ml_tuning_v05_J_q_rhs_max_trim_all_St}
    \caption{$\mathcal{E}_J$}
    \label{fig:MLJ_apriori_J}
  \end{subfigure}
  \caption{Per-case maximum errors (a) $\mathcal{E}_M$, (b) $\mathcal{E}_L$ and (c) $\mathcal{E}_J$,
  Eq.~\eqref{eq:q_error}, in the closure terms of the transport equation for $Q_{ijk}$,
  Eq.~\eqref{eq:closure_terms}, normalised by the closure-free part $\boldsymbol{T}^{0}$, on the
  held-out RDT test cases. Cases are sorted in decreasing order of error. Colours denote $St = 3$,
  $4$ and $5$. Solid lines: learned (non-linear) closure. Dashed lines: linear baseline with the
  harmonic part set to zero. In (c), $\boldsymbol{J}$ is reconstructed from the predictions of the
  learned $\boldsymbol{M}$ and $\boldsymbol{L}$ models, and its linear baseline sets the harmonic
  parts of $\boldsymbol{M}$, $\boldsymbol{L}$ and $\boldsymbol{J}$ all to zero.}
  \label{fig:MLJ_apriori}
\end{figure}

Figure~\ref{fig:MLJ_apriori} shows the errors in the closure terms. For $\boldsymbol{M}$, the
learned closure gives median errors between 1.7\% and 2.0\%, compared with 9\% to 19\% for the
linear baseline, and the error stays below 10\% in at least 94\% of the cases. For $\boldsymbol{L}$,
the median error is between 1.0\% and 1.2\%, against 10\% to 17\% for the linear baseline, and the
worst case is below 10\% at every $St$. The closure for $\boldsymbol{J}$ is the most accurate in this
measure, with median errors between 0.6\% and 0.8\% and worst cases below 6\%, against median errors
of 11\% to 13\% and worst cases of up to 40\% for the linear baseline. Since $\boldsymbol{J}$ is
reconstructed from the predicted $\boldsymbol{M}$ and $\boldsymbol{L}$, the errors in those closures
do not accumulate significantly in $\boldsymbol{J}$. The sharp drop at the right of the
$\mathcal{E}_J$ curves comes from cases with almost no mean strain, where $\boldsymbol{T}^{J}$ is
negligible compared with $\boldsymbol{T}^{0}$. Of the three closures, $\boldsymbol{M}$ contributes
the largest error to the transport equation, and its worst case grows from 9\% at $St = 3$ to 16\%
at $St = 5$, as for $\mathcal{E}_\Pi$.

For all three closures, the learned harmonic part accounts for most of the accuracy: removing it
raises the median error by a factor of 5 to 11 for $\boldsymbol{M}$, 9 to 16 for $\boldsymbol{L}$
and 15 to 19 for $\boldsymbol{J}$. Taken together, the median closure error is about 4\% of
$\|\boldsymbol{T}^{0}\|$, which, owing to the cancellation noted above, corresponds to several tens
of per cent of $\mathrm{d}Q_{ijk}/\mathrm{d}t$ itself. Whether the closures nonetheless remain
accurate once they are coupled to the transport equation for $Q_{ijk}$ is examined next.

\subsection{Canonical examples using a solver}
\label{subsec:cannonical_results}
In this section, the trained closures are placed inside the RDT-RANS equation for $\boldsymbol{Q}$ (Eq.~\eqref{eq:Q_rans_compact}) and tested over a range of canonical mean velocity gradients and frame rotations. Since the central quantity in RDT-RANS is the Reynolds stress anisotropy, comparisons are made on the normalized Reynolds stresses $r_{ij}$. For each case, the non-linear and the classical LRR and SSG models are integrated from isotropic initial conditions alongside the numerical RDT solution (Eq.~\eqref{eq:spectrum_full}).

The testing cases fall into three families, each adding one ingredient to the last. The first contains canonical irrotational strains: axisymmetric expansion, axisymmetric contraction, plane strain, and sequential plane strain. The second combines plane strain and mean rotation at unequal rates, giving strain-dominated or rotation-dominated flow on either side of pure shear. The third places homogeneous shear in a rotating frame, both at selected rotation rates and over a sweep. The second and third families proved challenging for the eddy-axis models of Kassinos~\cite{kassinos1995structure}; the non-linear model predicts both accurately while classical models fall short. For all cases tested here, every model remains realizable throughout the simulated time. 

\subsubsection{Irrotational strain}

\begin{figure}[htbp]
  \centering
  \begin{subfigure}[b]{0.48\textwidth}
    \centering
    \includesvg[width=\textwidth]{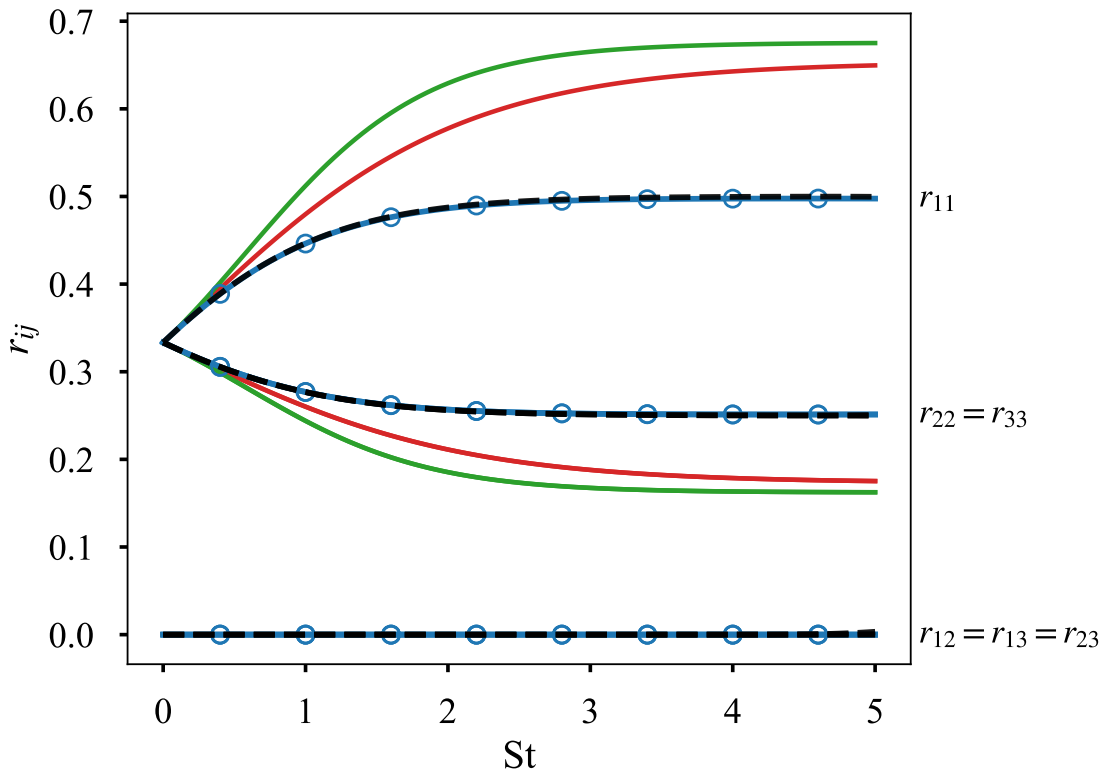}
    \caption{AXE}
    \label{fig:rij_axe}
  \end{subfigure}
  \hfill
  \begin{subfigure}[b]{0.48\textwidth}
    \centering
    \includesvg[width=\textwidth]{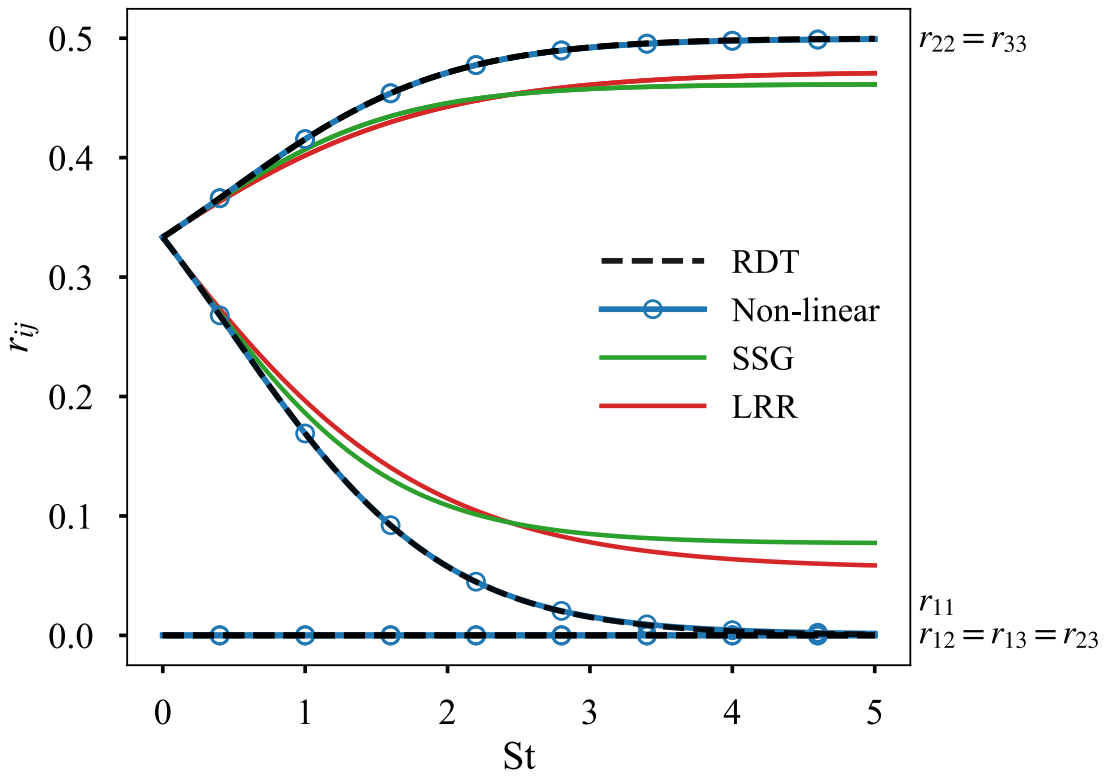}
    \caption{AXC}
    \label{fig:rij_axc}
  \end{subfigure}
\caption{Evolution of the normalized Reynolds stresses $r_{ij}$ from isotropic initial conditions for (a) axisymmetric expansion and (b) axisymmetric contraction, with mean velocity gradients given by Eq.~\eqref{eq:G_axe_axc_ps}. The black dashed lines indicate the numerical RDT solution and the colored lines indicate RANS solutions employing the mentioned models.} 
  \label{fig:rij_axisymmetric}
\end{figure}

\begin{figure}[htbp]
  \centering
  \begin{subfigure}[b]{0.48\textwidth}
    \centering
    \includesvg[width=\textwidth]{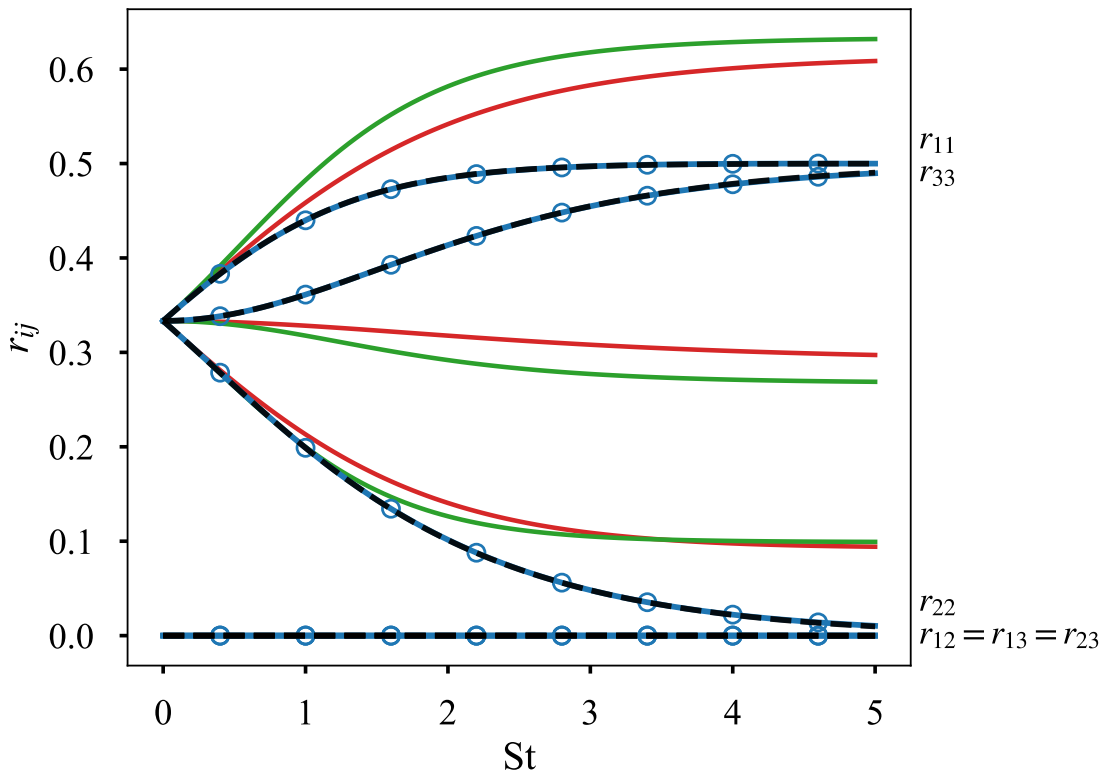}
    \caption{PS}
    \label{fig:rij_ps}
  \end{subfigure}
  \hfill
  \begin{subfigure}[b]{0.48\textwidth}
    \centering
    \includesvg[width=\textwidth]{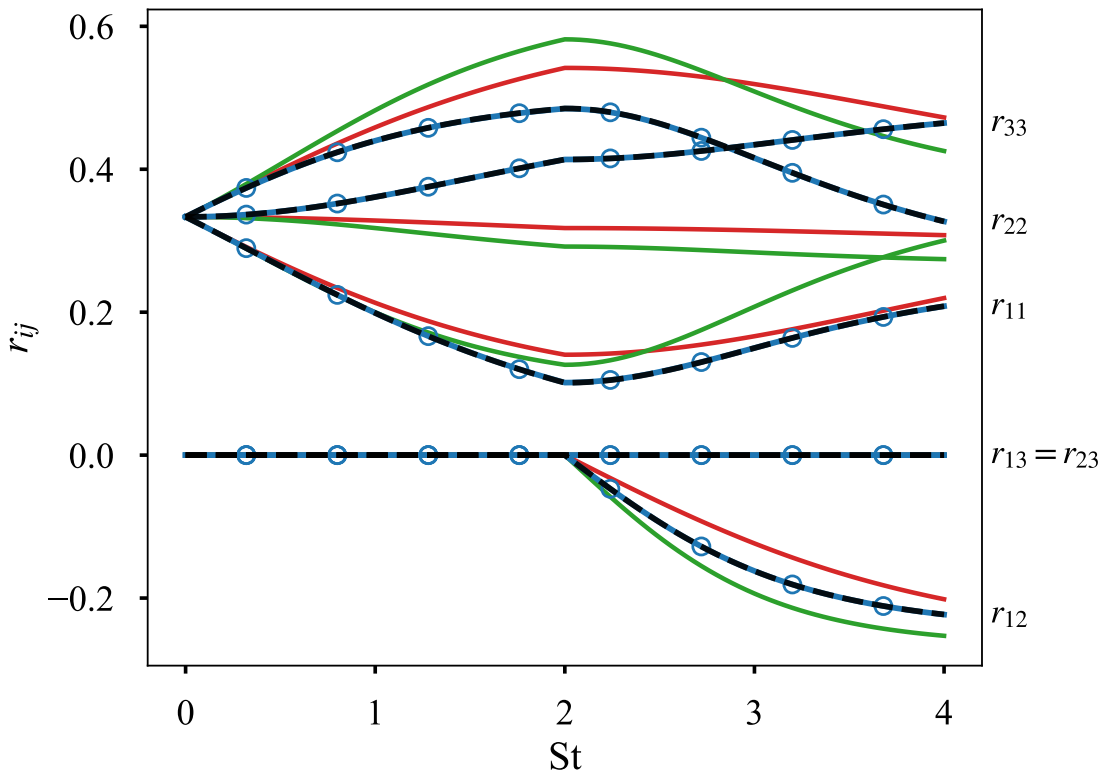}
    \caption{SS}
    \label{fig:rij_ss}
  \end{subfigure}
  \caption{Evolution of $r_{ij}$ for (a) plane strain and (b) sequential strain, with
    the strain axes rotated by $45^\circ$ about $x_3$ at $St = 2$. Mean velocity
    gradients from Eqs.~\eqref{eq:G_axe_axc_ps} and~\eqref{eq:G_ss}. Legend as in Fig.~\ref{fig:rij_axisymmetric}.}
  \label{fig:rij_plane_strain}
\end{figure}

The first family consists of irrotational strains: each $\boldsymbol{G}$ is symmetric, so there is no mean rotation, and there is no frame rotation, $\boldsymbol{\Omega}^c = \mathbf{0}$. Axisymmetric expansion (AXE), axisymmetric contraction (AXC) and plane strain (PS) have mean velocity gradients
\begin{equation}
\boldsymbol{G}^{\mathrm{AXE}} = S\begin{pmatrix}
-1 & 0 & 0 \\
0 & \tfrac{1}{2} & 0 \\
0 & 0 & \tfrac{1}{2}
\end{pmatrix},
\qquad
\boldsymbol{G}^{\mathrm{AXC}} = S\begin{pmatrix}
1 & 0 & 0 \\
0 & -\tfrac{1}{2} & 0 \\
0 & 0 & -\tfrac{1}{2}
\end{pmatrix},
\qquad
\boldsymbol{G}^{\mathrm{PS}} = S\begin{pmatrix}
-1 & 0 & 0 \\
0 & 1 & 0 \\
0 & 0 & 0
\end{pmatrix},
\label{eq:G_axe_axc_ps}
\end{equation}
and each is integrated to $St = 5$. The sequential strain case (SS) tests how the models respond to a sudden change in the strain axes. Plane strain $\boldsymbol{G}^{\mathrm{SS}}_1$ is applied for $0 \le St < 2$. Its principal axes are then rotated by $45^\circ$ about $x_3$ to give $\boldsymbol{G}^{\mathrm{SS}}_2$, and the integration continues to $St = 4$ from the state reached at $St = 2$:
\begin{equation}
\boldsymbol{G}^{\mathrm{SS}}_1 = S\begin{pmatrix}
1 & 0 & 0 \\
0 & -1 & 0 \\
0 & 0 & 0
\end{pmatrix}, \quad 0 \le St < 2,
\qquad\qquad
\boldsymbol{G}^{\mathrm{SS}}_2 = S\begin{pmatrix}
0 & 1 & 0 \\
1 & 0 & 0 \\
0 & 0 & 0
\end{pmatrix}, \quad 2 \le St \le 4.
\label{eq:G_ss}
\end{equation}
Both stages are symmetric, so SS remains irrotational throughout. The resulting $r_{ij}$ evolutions are shown in Figs.~\ref{fig:rij_axisymmetric} and~\ref{fig:rij_plane_strain}.

In all four irrotational cases, the non-linear model closely follows the numerical RDT solution over the whole integration: its curves lie on the dashed RDT lines and reach the correct limiting states. The linear model agrees with RDT only at small strain, up to $St \approx 1$, and then drifts towards incorrect steady-state values. 

\subsubsection{Plane strain with mean rotation}

\begin{figure}[htbp]
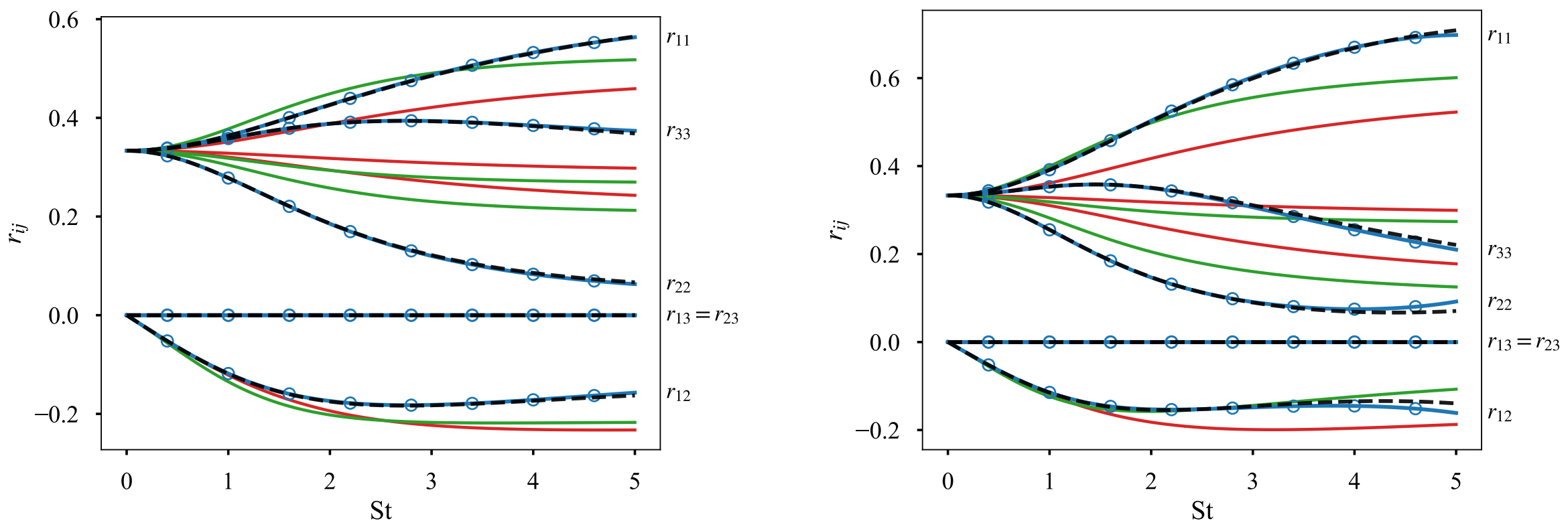

  \centering
  \begin{subfigure}[b]{0.48\textwidth}
    \centering
    \includesvg[width=\textwidth]{figs/can_v4/lrg_ml_tuning_v05_unequal_strain_rotation_m0p75_rij_evolution_lrr_ssg.svg}
    \caption{$\Omega = 0.75\,S$ (hyperbolic)}
    \label{fig:rij_unequal_hyperbolic}
  \end{subfigure}
  \hfill
  \begin{subfigure}[b]{0.48\textwidth}
    \centering
    \includesvg[width=\textwidth]{figs/can_v4/lrg_ml_tuning_v05_unequal_strain_rotation_m1p25_rij_evolution_lrr_ssg.svg}
    \caption{$\Omega = 1.25\,S$ (elliptic)}
    \label{fig:rij_unequal_elliptic}
  \end{subfigure}
  \caption{Evolution of $r_{ij}$ for unequal plane strain and rotation rate,
    Eq.~\eqref{eq:G_unequal_cases}: (a) a strain-dominated flow with hyperbolic
    streamlines and (b) a rotation-dominated flow with elliptic streamlines. Legend as in Fig.~\ref{fig:rij_axisymmetric}. }
  \label{fig:rij_unequal}
\end{figure}

The second family adds mean rotation to plane strain, with no frame rotation, $\boldsymbol{\Omega}^c = \mathbf{0}$. The mean velocity gradient is
\begin{equation}
\boldsymbol{G} = \begin{pmatrix}
0 & \dfrac{S + \Omega}{2} & 0 \\[1em]
\dfrac{S - \Omega}{2} & 0 & 0 \\[0.5em]
0 & 0 & 0
\end{pmatrix},
\label{eq:G_unequal}
\end{equation}
whose symmetric part has principal strain rates $\pm S/2$ and whose antisymmetric part corresponds to a mean vorticity of magnitude $\Omega$ about $x_3$. The ratio $\Omega/S$ sets the character of the flow. For $\Omega < S$ the flow is strain dominated, with hyperbolic streamlines; for $\Omega > S$ it is rotation dominated, with elliptic streamlines. The two regimes are separated by pure shear at $\Omega = S$. Kassinos~\cite{kassinos1995structure} notes that linear eddy-axis models perform well in strain-dominated flows but degrade in rotation-dominated ones. One case is therefore tested on each side of pure shear, the hyperbolic case $\Omega = 0.75\,S$ and the elliptic case $\Omega = 1.25\,S$:
\begin{equation}
\boldsymbol{G}\big|_{\Omega = 0.75 S} = S\begin{pmatrix}
0 & \tfrac{7}{8} & 0 \\
\tfrac{1}{8} & 0 & 0 \\
0 & 0 & 0
\end{pmatrix},
\qquad
\boldsymbol{G}\big|_{\Omega = 1.25 S} = S\begin{pmatrix}
0 & \tfrac{9}{8} & 0 \\
-\tfrac{1}{8} & 0 & 0 \\
0 & 0 & 0
\end{pmatrix},
\label{eq:G_unequal_cases}
\end{equation}
each integrated to $St = 5$ (Fig.~\ref{fig:rij_unequal}).

The non-linear model evidently performs well in both the hyperbolic (Fig.~\ref{fig:rij_unequal_hyperbolic}) and the elliptic (Fig.~\ref{fig:rij_unequal_elliptic}) flow, with errors appearing only at very high $St$. The classical models deviate beginning in the low $St$ range. 

\subsubsection{Homogeneous shear in a rotating frame}

The third family takes homogeneous shear in the presence of frame rotation. This configuration is relevant for turbo-machinery applications\cite{bertoglio1982homogeneous, speziale1989prediction}. It is the $\Omega = S$ limit of Eq.~\eqref{eq:G_unequal}, and places it in a frame rotating about $x_3$:
\begin{equation}
\boldsymbol{G}^{\mathrm{HS}} = \begin{pmatrix}
0 & S & 0 \\
0 & 0 & 0 \\
0 & 0 & 0
\end{pmatrix},
\qquad
\boldsymbol{\Omega}^c = \left(0,\, 0,\, \Omega^f/2\right),
\label{eq:G_shear_rotation}
\end{equation}
where $\Omega^f$ is the frame rotation rate. 

\begin{figure}[htbp]
  \centering
  \begin{subfigure}[b]{0.48\textwidth}
    \centering
    \includesvg[width=\textwidth]{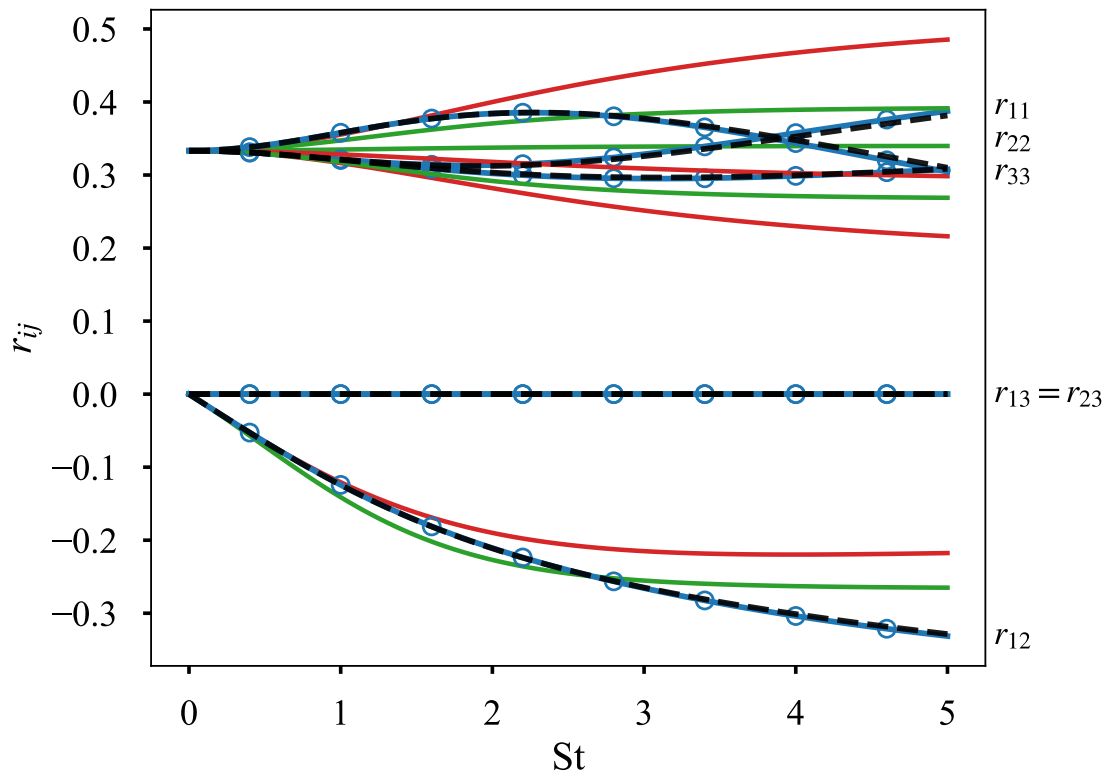}
    \caption{$\Omega^f/S = 0.5$}
    \label{fig:rij_shear_rot_p0p25}
  \end{subfigure}
  \hfill
  \begin{subfigure}[b]{0.48\textwidth}
    \centering
    \includesvg[width=\textwidth]{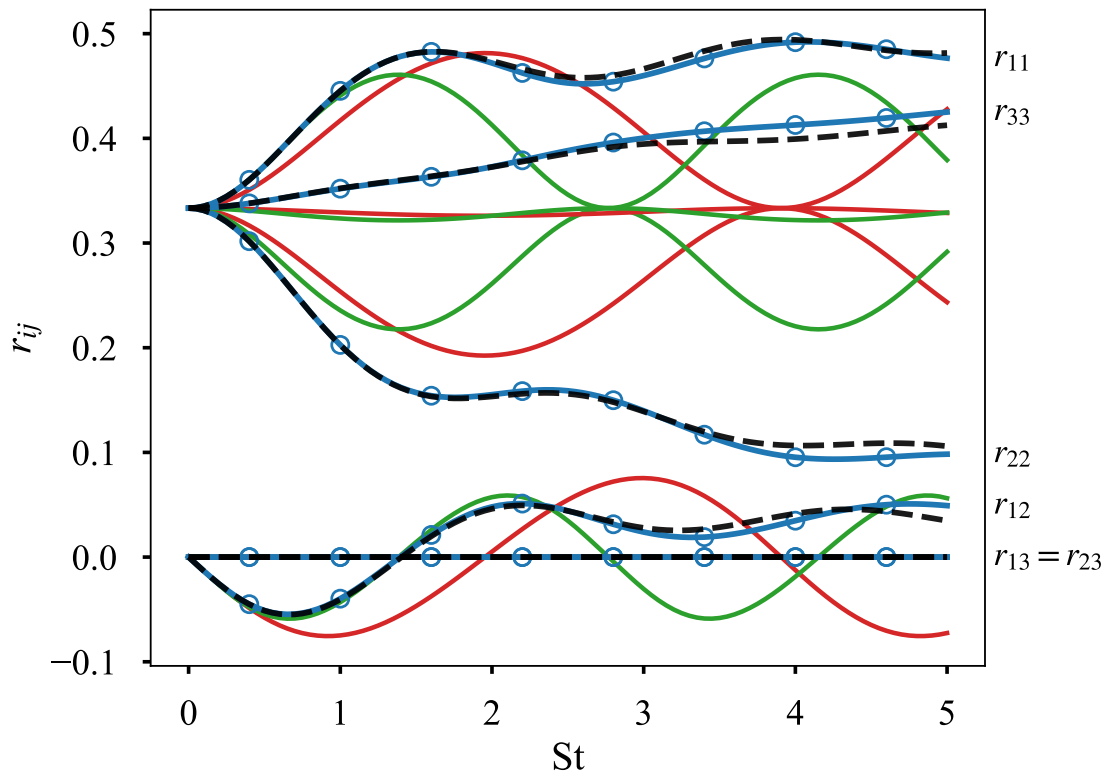}
    \caption{$\Omega^f/S = -1$}
    \label{fig:rij_shear_rot_m0p5}
  \end{subfigure}
  \caption{Evolution of the normalized Reynolds stresses $r_{ij}$ from isotropic initial conditions for homogeneous shear in a frame rotating at (a) $\Omega^f/S = 0.5$ and (b) $\Omega^f/S = -1$, with the mean velocity gradient and frame rotation given by Eq.~\eqref{eq:G_shear_rotation}. Legend as in Fig.~\ref{fig:rij_axisymmetric}.}
  \label{fig:rij_shear_rotation}
\end{figure}

Depending on its rate, frame rotation can either destabilize or stabilize homogeneous shear. Linear theory predicts that rotation destabilizes the flow for $0 < \Omega^f/S < 1$, most strongly at $\Omega^f/S = 0.5$, and stabilizes it otherwise, where the stresses oscillate instead of growing\cite{bradshaw1969analogy, speziale1989prediction, salhi1997analysis}. 
Two single cases are first integrated to $St = 5$ (Fig.~\ref{fig:rij_shear_rotation}): $\Omega^f/S = 0.5$, the most destabilizing rate, and $\Omega^f/S = -1$, a strongly stabilizing one.

\begin{figure}[htbp]
  \centering
  \begin{subfigure}[b]{0.48\textwidth}
    \centering
    \includesvg[width=\textwidth]{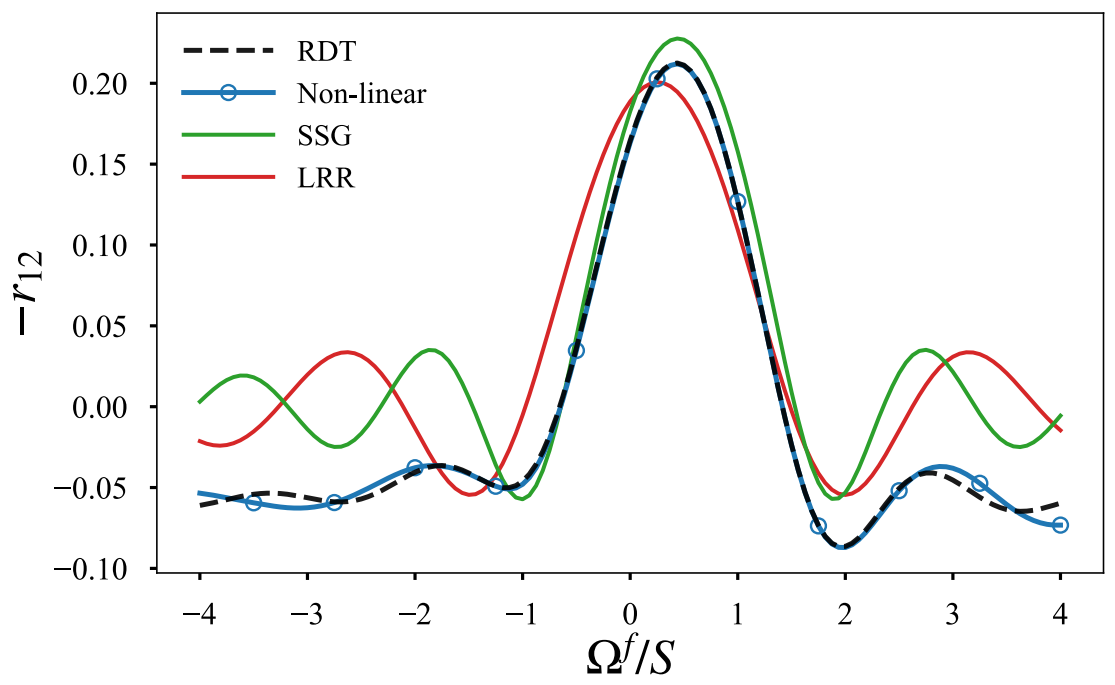}
    \caption{$St = 2.0$}
    \label{fig:r12_vs_omega_f_st2p0}
  \end{subfigure}
  \hfill
  \begin{subfigure}[b]{0.48\textwidth}
    \centering
    \includesvg[width=\textwidth]{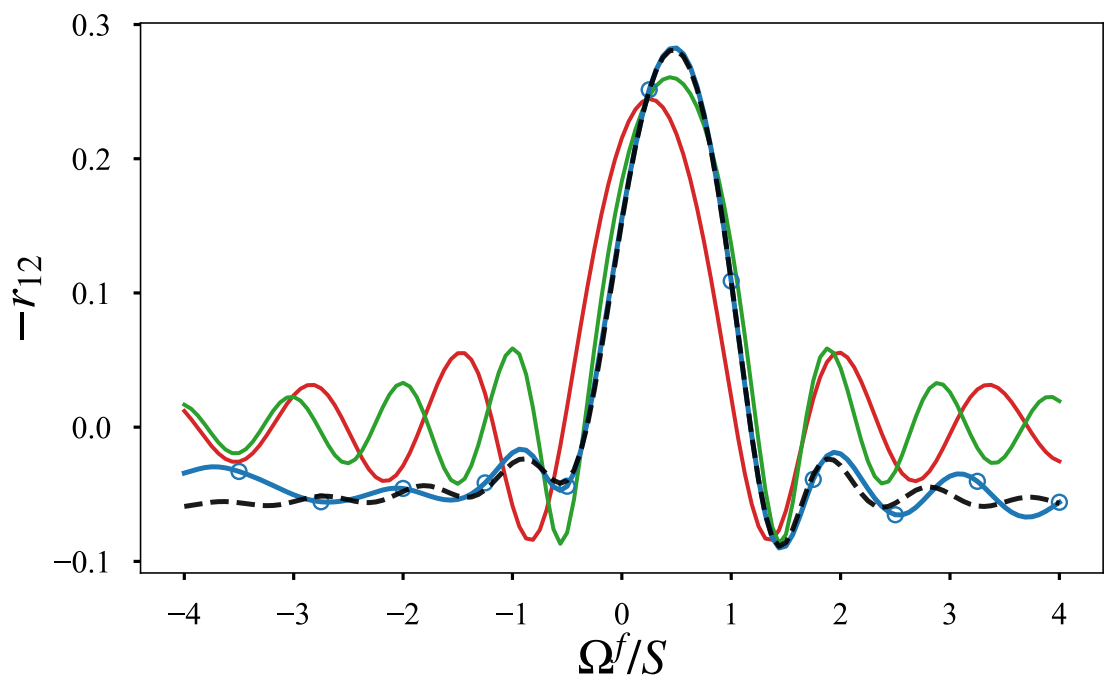}
    \caption{$St = 3.4$}
    \label{fig:r12_vs_omega_f_st3p4}
  \end{subfigure}
  \caption{Shear stress $-r_{12}$ against the frame rotation rate $\Omega^f/S$ for homogeneous shear in a rotating frame, Eq.~\eqref{eq:G_shear_rotation}, at (a) $St = 2.0$ and (b) $St = 3.4$, from 129 cases with $\Omega^f/S \in [-4, 4]$. Legend as in Fig.~\ref{fig:rij_axisymmetric}.}
  \label{fig:r12_vs_omega_f}
\end{figure}

In both cases, the non-linear model follows the numerical RDT solution over the whole integration, with small deviations appearing only near $St = 5$ for $\Omega^f/S = -1$. This agreement is notable for $\Omega^f/S = -1$, one of the most demanding cases considered by Kassinos~\cite{kassinos1995structure}, where the eddy-axis models deviated significantly from RDT. In this stabilized case, the stresses oscillate and $r_{12}$ changes sign. The non-linear model captures it, whereas the classical models returns to the wrong sign over most of the second half of the integration. In both cases, the classical model drifts away from RDT even at low to moderate $St$ values.

\begin{figure}[htbp]
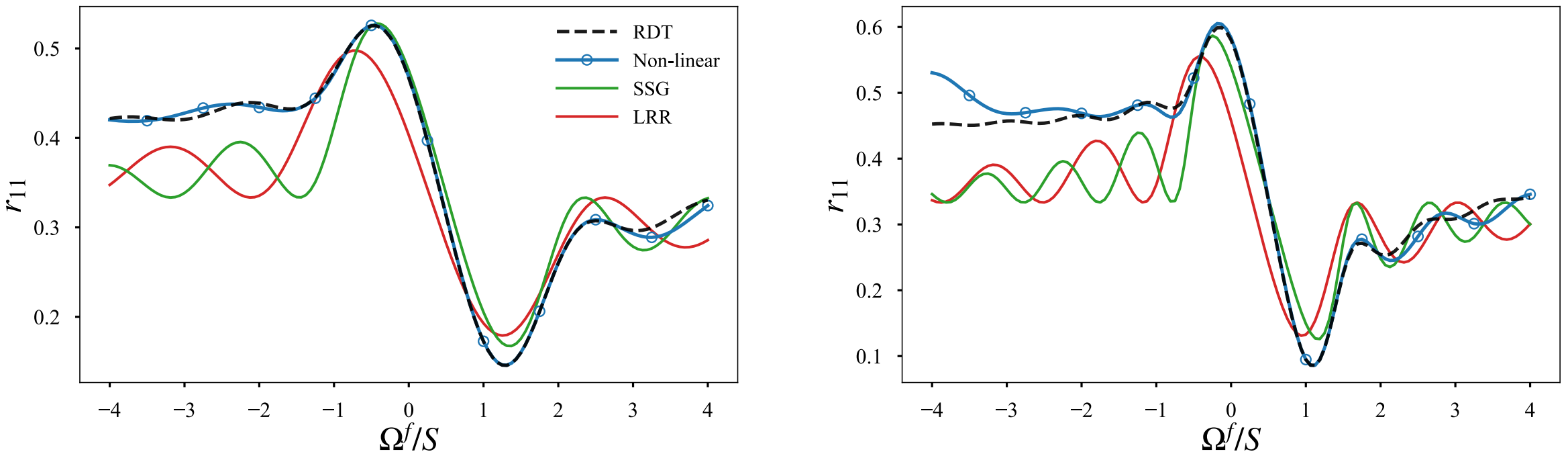

  \centering
  \begin{subfigure}[b]{0.48\textwidth}
    \centering
    \includesvg[width=\textwidth]{figs/can_v4/lrg_ml_tuning_v05_shear_plus_frame_rotation_r11_vs_omega_f_st2.00_lrr_ssg.svg}
    \caption{$St = 2.0$}
    \label{fig:r11_vs_omega_f_st2p0}
  \end{subfigure}
  \hfill
  \begin{subfigure}[b]{0.48\textwidth}
    \centering
    \includesvg[width=\textwidth]{figs/can_v4/lrg_ml_tuning_v05_shear_plus_frame_rotation_r11_vs_omega_f_st3.40_lrr_ssg.svg}
    \caption{$St = 3.4$}
    \label{fig:r11_vs_omega_f_st3p4}
  \end{subfigure}
  \caption{Streamwise normal stress $r_{11}$ against the frame rotation rate $\Omega^f/S$ for homogeneous shear in a rotating frame, Eq.~\eqref{eq:G_shear_rotation}, at (a) $St = 2.0$ and (b) $St = 3.4$, from 129 cases with $\Omega^f/S \in [-4, 4]$. Legend as in Fig.~\ref{fig:rij_axisymmetric}.}
  \label{fig:r11_vs_omega_f}
\end{figure}

To examine the full range of rotation rates, the shear flow is swept over 129 frame rotation rates, $\Omega^f/S \in [-4, 4]$ in steps of $0.0625$. Each case is integrated from isotropic initial conditions to $St = 3.4$ with $\Delta St = 0.02$, so that the stresses are available at $St = 2.0$ and $3.4$ without interpolation. Figures~\ref{fig:r12_vs_omega_f} and~\ref{fig:r11_vs_omega_f} show $-r_{12}$ and $r_{11}$, respectively, as functions of $\Omega^f/S$.

For the shear stress, the non-linear model follows RDT across the whole range at both times. It captures both the peak in $-r_{12}$ near the most destabilizing rate, $\Omega^f/S \approx 0.5$, and the oscillatory response in the stabilized regimes $\Omega^f/S < 0$ and $\Omega^f/S > 1$. LRR and SSG are qualitatively correct only for $-1 \lesssim \Omega^f/S \lesssim 1.5$. There, SSG places the peak correctly but overpredicts it at $St = 2.0$ and underpredicts it at $St = 3.4$, while LRR shifts it to $\Omega^f/S \approx 0.25$ and underpredicts it at both times. Outside this range, both models oscillate about zero, predicting a positive $-r_{12}$ where RDT gives a small negative value.

The streamwise normal stress gives a similar picture. The non-linear model tracks RDT across the full range at $St = 2.0$, including the maximum in $r_{11}$ near $\Omega^f/S \approx -0.5$ and the minimum near $\Omega^f/S \approx 1$. At $St = 3.4$, it deviates only for $\Omega^f/S \lesssim -3$. LRR and SSG underpredict the depth of the minimum, and LRR also underpredicts the maximum and shifts it towards negative $\Omega^f/S$. For $\Omega^f/S \lesssim -1$, both models fall well below RDT, oscillating down to the isotropic value $1/3$ instead of following the nearly constant RDT level near $0.45$, with errors of up to $0.10$ at $St = 2.0$ and $0.15$ at $St = 3.4$. For $\Omega^f/S \gtrsim 1.5$, they produce spurious oscillations about the RDT solution.

The non-linear model, like the numerical RDT solution, is consistent with the linear spectral calculations of Bertoglio~\cite{bertoglio1982homogeneous}, the large-eddy simulations of Bardina et al.~\cite{bardina1983improved}, and the particle representation method (PRM) results of Kassinos~\cite{kassinos1995structure}. The eddy-axis models of Kassinos~\cite{kassinos1995structure} capture the qualitative trends in $r_{11}$ and $r_{22}$ with rotation rate but show a pronounced offset from these results, whereas the non-linear model does not.

\section{Conclusions}
\label{sec:conclusions}

This work develops closures for the Reynolds-averaged equations in the rapid distortion limit. In this limit the mean velocity gradient is fixed, so the central modeling target is the evolution of the Reynolds stress anisotropy. Accurate prediction of the anisotropy under rapid distortion captures the rapid, linear part of the turbulence response, and closures that represent this part correctly provide a foundation for more general models.

The Reynolds stress tensor $\boldsymbol{R}$ alone cannot distinguish turbulence states with different structure, and the dimensionality $\boldsymbol{D}$ and stropholysis $\boldsymbol{Q}^*$ tensors are needed to describe them. Although the importance of these structure tensors has long been recognized, systematic tools for building models that depend non-linearly on them have been lacking, and as a result existing structure-based closures have remained linear in $\boldsymbol{R}, \boldsymbol{D}$ and $\boldsymbol{Q}^*$.

To address this, a transport equation for the tensor $\boldsymbol{Q}$ was derived in the presence of frame rotation. Since $\boldsymbol{R}$, $\boldsymbol{D}$ and $\boldsymbol{Q}^*$ are all obtained from $\boldsymbol{Q}$, a single equation governs the evolution of all three. The unclosed terms in this equation are the tensors $\boldsymbol{M}$, $\boldsymbol{L}$ and $\boldsymbol{J}$, and modeling them is the closure  in RDT-RANS.

Two mathematical tools were used to build these closures. The first is the harmonic, or irreducible Cartesian, decomposition. Applied to the inputs, it shows that $\boldsymbol{R}$, $\boldsymbol{D}$ and $\boldsymbol{Q}^*$ appear as distinct irreducible components of $\boldsymbol{Q}$. Applied to the unclosed terms, it separates out the index symmetries and trace constraints of $\boldsymbol{M}$, $\boldsymbol{L}$ and $\boldsymbol{J}$ exactly, leaving only their symmetric, trace-free harmonic parts $\boldsymbol{M}^h$, $\boldsymbol{L}^h$ and $\boldsymbol{J}^h$ to be modeled. For models linear in the structure tensors, the decomposition alone gives the most general form consistent with the symmetry and trace constraints, and these constraints fix every coefficient, so no free parameters remain. It recovers the linear models of Kassinos $\&$ Reynolds for $\boldsymbol{M}$ and $\boldsymbol{L}$, and gives a linear model for $\boldsymbol{J}$ for the first time. The second tool is the theory of covariant modules over invariant rings. Their minimal generators give the most general polynomial maps from harmonic tensor inputs to harmonic tensor outputs, which is exactly the form useful for $\boldsymbol{M}^h$, $\boldsymbol{L}^h$ and $\boldsymbol{J}^h$. Together, the two tools yield complete non-linear tensor-basis models in terms of the extended set of structure tensors.

The models were trained on a broad set of RDT solutions. The data span a wide range of anisotropic states in $\boldsymbol{R}$ and $\boldsymbol{D}$, and a new realizability constraint on $\boldsymbol{Q}^*$ shows that they also cover a wide range of stropholysis states. The model coefficients were learned with neural networks. For the unclosed terms, the non-linear models give errors about an order of magnitude lower than the linear models of Kassinos and Reynolds, and nearly two orders of magnitude lower than the classical LRR and SSG models. Errors measured in the $\boldsymbol{Q}$ budget remain below $10\%$ in all cases for the non-linear models, an order of magnitude lower than for the linear or classical models.

Finally, the models were placed in an RDT-RANS solver and tested on three families of canonical flows. For irrotational strains, the non-linear model follows RDT over the whole integration and recovers the anisotropic limiting states of axisymmetric expansion and contraction up to large distortions, whereas the linear and classical model drifts beyond $St \approx 1$. For plane strain with unequal mean rotation, the non-linear model is accurate in both strain-dominated and rotation-dominated flows; overcoming a challenge faced by the eddy-axis models. For homogeneous shear in a rotating frame, the non-linear model agrees with RDT over 129 rotation rates, including the strongly stabilized case $\Omega^f/S = -1$, which was among the most difficult cases for earlier eddy-axis models, and is consistent with spectral, LES and PRM results from the literature. The non-linear models were also found to remain realizable in every case tested. The non-linear model does deviate slightly from RDT at large total strain $St$ and at high frame rotation rates. These results show that non-linear structure-tensor closures, built with the tools developed here, offer a promising direction for RANS modeling of rapidly distorted turbulence, and their extension to more general flow regimes is in progress. Structure-tensor-based RANS closures for both homogeneous and inhomogeneous
flows are currently in development.

\bibliographystyle{unsrt}
\bibliography{sample}

\appendix
\section{Realizability of Stropholysis tensor}
\label{apx:Qs_realizability}

\begin{theorem}\label{thm:Q_bound}
For any statistically homogeneous incompressible field with $q^2 > 0$,
\begin{equation}
  0 \;\le\; \frac{Q^{*}_{ijk}Q^{*}_{ijk}}{q^{4}} \;\le\; \frac{1}{6}.
\end{equation}
\end{theorem}

\begin{proof}
Write $|\boldsymbol{A}| = (A_{ijk}A_{ijk})^{1/2}$. The lower bound holds because $Q^{*}_{ijk}Q^{*}_{ijk}$ is a sum of squares of real components. For the upper bound, consider any wavevector $\boldsymbol{\kappa} \neq \boldsymbol{0}$ and let $\boldsymbol{n} = \boldsymbol{\kappa}/\kappa$. Only the real part of $\boldsymbol{\phi}$ contributes to Eq.~\eqref{eq:Q_from_phi}, since the imaginary part is odd in $\boldsymbol{\kappa}$ while the kernel $\varepsilon_{ipq}n_p n_k$ is even; henceforth $\boldsymbol{\phi}$ denotes this real part. It is symmetric and positive semidefinite, and by incompressibility it satisfies $\phi_{ij}n_j = 0$. Hence $\boldsymbol{\phi}(\boldsymbol{\kappa})$ has an orthonormal eigenbasis $\{\boldsymbol{n}, \boldsymbol{v}^{1}, \boldsymbol{v}^{2}\}$ with eigenvalues $\{0, \lambda_1, \lambda_2\}$, $\lambda_a \ge 0$, all depending on $\boldsymbol{\kappa}$, and its eigendecomposition is
\begin{equation*}
  \phi_{ij} = \lambda_1 v^{1}_i v^{1}_j + \lambda_2 v^{2}_i v^{2}_j,
  \qquad\text{so that}\qquad
  \phi_{kk} = \lambda_1 + \lambda_2 .
\end{equation*}
Since $\varepsilon_{ipq}\, n_p\, v_q = (\boldsymbol{n}\times\boldsymbol{v})_i$, using Eqs.~\eqref{eq:Q_to_Qstar} and~\eqref{eq:Q_from_phi}, $\boldsymbol{Q}^{*}$ becomes
\begin{equation*}
  \boldsymbol{Q}^{*} = \int \sum_{a=1}^{2} \lambda_a \operatorname{Sym}\bigl(\boldsymbol{w}^{a}\otimes\boldsymbol{v}^{a}\otimes\boldsymbol{n}\bigr)\,\mathrm{d}^3\kappa,
  \qquad \boldsymbol{w}^{a} = \boldsymbol{n}\times\boldsymbol{v}^{a}.
\end{equation*}
For each $a$, the vectors $\boldsymbol{w}^{a}$, $\boldsymbol{v}^{a}$, $\boldsymbol{n}$ are orthonormal, so we may evaluate the norm in the basis $\boldsymbol{e}_1 = \boldsymbol{w}^{a}$, $\boldsymbol{e}_2 = \boldsymbol{v}^{a}$, $\boldsymbol{e}_3 = \boldsymbol{n}$, since $|\cdot|$ is invariant under orthogonal changes of basis. In this basis the only nonzero component of $\boldsymbol{w}^{a}\otimes\boldsymbol{v}^{a}\otimes\boldsymbol{n}$ is the $(1,2,3)$ component, equal to $1$. Symmetrizing spreads this entry equally over the six permutations of $(1,2,3)$, so $\operatorname{Sym}(\boldsymbol{w}^{a}\otimes\boldsymbol{v}^{a}\otimes\boldsymbol{n})$ has exactly six nonzero components, each equal to $1/6$. Hence
\begin{equation*}
  \bigl|\operatorname{Sym}(\boldsymbol{w}^{a}\otimes\boldsymbol{v}^{a}\otimes\boldsymbol{n})\bigr| = \Bigl[6\left(\tfrac{1}{6}\right)^2\Bigr]^{1/2} = \frac{1}{\sqrt{6}} .
\end{equation*}
By the triangle inequality, using $\lambda_a \ge 0$ and $\phi_{kk} = \lambda_1 + \lambda_2$,
\begin{equation*}
  |\boldsymbol{Q}^{*}| \le \frac{1}{\sqrt{6}} \int \sum_{a} \lambda_a\,\mathrm{d}^3\kappa = \frac{1}{\sqrt{6}} \int \phi_{kk}\,\mathrm{d}^3\kappa = \frac{q^2}{\sqrt{6}} .
\end{equation*}
\end{proof}

\section{LRR, IP and SSG models}
\label{apx:lrr_ip}
The LRR model of \cite{launder1975progress} closes the rapid pressure--strain
correlation as a linear function of the Reynolds stresses and the mean velocity
gradient,
\begin{equation}
  \Pi^{\mathrm{LRR}}_{ij} = -\frac{C_2 + 8}{11}\Bigl(\mathcal{P}_{ij} - \tfrac{2}{3}\mathcal{P}\,\delta_{ij}\Bigr)
  - \frac{30 C_2 - 2}{55}\, k \left(\frac{\partial \overline{U}_i}{\partial x_j} + \frac{\partial \overline{U}_j}{\partial x_i}\right)
  - \frac{8 C_2 - 2}{11}\Bigl(\mathcal{D}_{ij} - \tfrac{2}{3}\mathcal{P}\,\delta_{ij}\Bigr),
\end{equation}
where $\mathcal{P}_{ij} = -\langle u_i u_k \rangle \partial \overline{U}_j/\partial x_k
- \langle u_j u_k \rangle \partial \overline{U}_i/\partial x_k$ is the production tensor,
$\mathcal{D}_{ij} = -\langle u_i u_k \rangle \partial \overline{U}_k/\partial x_j
- \langle u_j u_k \rangle \partial \overline{U}_k/\partial x_i$,
$\mathcal{P} = \mathcal{P}_{kk}/2$, $k = \langle u_k u_k \rangle/2$, and $C_2 = 0.4$.
It is the most general form that is linear in the anisotropy, satisfies the symmetry and
trace conditions, and reduces to the exact rapid-distortion result for isotropic turbulence.

The isotropization-of-production (IP) model keeps only
the first of these terms,
\begin{equation}
  \Pi^{\mathrm{IP}}_{ij} = -C_2 \Bigl(\mathcal{P}_{ij} - \tfrac{2}{3}\mathcal{P}\,\delta_{ij}\Bigr),
  \qquad C_2 = \tfrac{3}{5},
\end{equation}
so the pressure--strain correlation drives the production tensor towards isotropy.
The value $C_2 = 3/5$ makes the model exact for rapid distortion of initially
isotropic turbulence. Both models depend on the turbulence only through the Reynolds
stress tensor, so they cannot represent the dimensionality and circulicity
information carried by $\boldsymbol{D}$ and $\boldsymbol{Q}$. Here both are evaluated with
the exact Reynolds stresses from the RDT data, so their errors come from the closure
form alone.

The SSG model of \cite{speziale1991modelling} extends LRR with terms that are nonlinear in the anisotropy. Only its rapid part, the terms that scale with the mean velocity gradient, is used here:
\begin{equation}
  \Pi^{\mathrm{SSG}}_{ij} = -C_1^{*}\,\mathcal{P}\, b_{ij}
  + \Bigl(C_3 - C_3^{*}\, \mathit{II}_b^{1/2}\Bigr) k\, S_{ij}
  + C_4\, k \Bigl(b_{ik} S_{jk} + b_{jk} S_{ik} - \tfrac{2}{3}\, b_{mn} S_{mn}\, \delta_{ij}\Bigr)
  + C_5\, k \bigl(b_{ik} W_{jk} + b_{jk} W_{ik}\bigr),
\end{equation}
where $b_{ij} = \langle u_i u_j \rangle / 2k - \delta_{ij}/3$ is the anisotropy tensor, $\mathit{II}_b = b_{ij} b_{ij}$, $S_{ij}$ and $W_{ij}$ are the symmetric and antisymmetric parts of $\partial \overline{U}_i/\partial x_j$, $\mathcal{P} = -2k\, b_{ij} S_{ij}$, and
$C_1^{*} = 1.8$, $C_3 = 0.8$, $C_3^{*} = 1.3$, $C_4 = 1.25$, $C_5 = 0.4$. The slow terms, which scale with the dissipation rate, are omitted. With $C_1^{*} = C_3^{*} = 0$, $C_4 = 19.2/11$ and $C_5 = 14.4/11$, the expression reduces to the LRR model above.
The $C_1^{*}$ and $C_3^{*}$ terms make SSG nonlinear in $b_{ij}$, but like LRR and IP it depends on the turbulence only through the Reynolds stresses. It is evaluated in the same
way, with the exact Reynolds stresses from the RDT data.

\section{Closure Model Architectures}
\label{apx:model_architectures}

The degree-three invariants and covariants of Section~\ref{subsec:methods_cov_module} serve as representative examples. The models for $\boldsymbol{M}^h$, $\boldsymbol{L}^h$ and $\boldsymbol{J}^h$ used
in this work are instead built on invariants and covariants up to degree $5$, with the
sizes given in the table below. Given their number, they are not listed here;
they are available in the accompanying software.

\begin{table}[htbp]
  \centering
  \label{tab:basis_sizes}
  \begin{tabular}{lccc}
    \hline
     & $\boldsymbol{M}^h$ & $\boldsymbol{L}^h$ & $\boldsymbol{J}^h$ \\
    \hline
    Invariants & $51$ & $51$ & $51$ \\
    Covariants & $237$ & $237$ & $258$ \\
    \hline
  \end{tabular}
  \caption{Number of invariants and covariants, up to degree five, for each model.}
\end{table}

Each coefficient map is a fully connected network with three hidden layers of width $256$,
each followed by RMS normalization, a SiLU activation and dropout with probability $0.2$.
The models are trained with AdamW (learning rate $2\times10^{-3}$, weight decay $10^{-2}$)
and a one-cycle learning-rate schedule for $500$ epochs with batches of $32$. The $1024$
RDT cases are split by case into five stratified folds, one of which is held out for
validation. The training and validation mean squared errors of the $q^2$-normalized
harmonic tensors are $\mathcal{O}(10^{-6})$ for $\boldsymbol{M}^h$ and $\boldsymbol{L}^h$
and $\mathcal{O}(10^{-7})$ for $\boldsymbol{J}^h$. Raising the degrees further enlarges the bases considerably for little gain. At degree
seven, for example, there are $171$ invariants, $785$ covariants for $\boldsymbol{M}^h$ and
$\boldsymbol{L}^h$ and $1192$ covariants for $\boldsymbol{J}^h$, yet the training and
validation errors improve by only $\approx 2\%$. Therefore, the maximum degree is capped at $5$ for the current modeling problem. 

\end{document}